\documentclass[a4paper,UKenglish,cleveref,autoref,thm-restate]{jsat}

\title{\decdnnfrs: A Framework for Querying d-DNNF}
\titlerunning{\decdnnfrs: A Framework for Querying d-DNNF}

\author{Jean-Marie Lagniez}{Univ. Artois, CNRS, CRIL, France \and \url{https://www.cril.univ-artois.fr/~lagniez/}}{lagniez@cril.fr}{https://orcid.org/0000-0002-6557-4115}{}
\author{Emmanuel Lonca}{Univ. Artois, CNRS, CRIL, France \and \url{https://www.cril.univ-artois.fr/~lonca/}}{lonca@cril.fr}{https://orcid.org/0000-0002-9502-2821}{}
\authorrunning{J-M. Lagniez and E. Lonca}
\Copyright{Jean-Marie Lagniez and Emmanuel Lonca}

\category{}

\relatedversion{This article extends a tool paper that appeared at SAT 2026.}
\relatedversiondetails[linktext={Conference Version}, cite=LagniezLonca:SAT2026]{Previous Version}{https://doi.org/10.4230/LIPIcs.SAT.2026.38}

\supplement{The source code of the tool described in this article is here:}
\supplementdetails[subcategory={Source Code}]{Rust library and CLI application}{https://github.com/crillab/decdnnf_rs}
\supplementdetails[subcategory={Source Code}]{C bindings}{https://github.com/crillab/decdnnf_rs_c}
\supplementdetails[subcategory={Source Code}]{Python bindings}{https://github.com/crillab/decdnnf_rs_py}

\funding{\flag{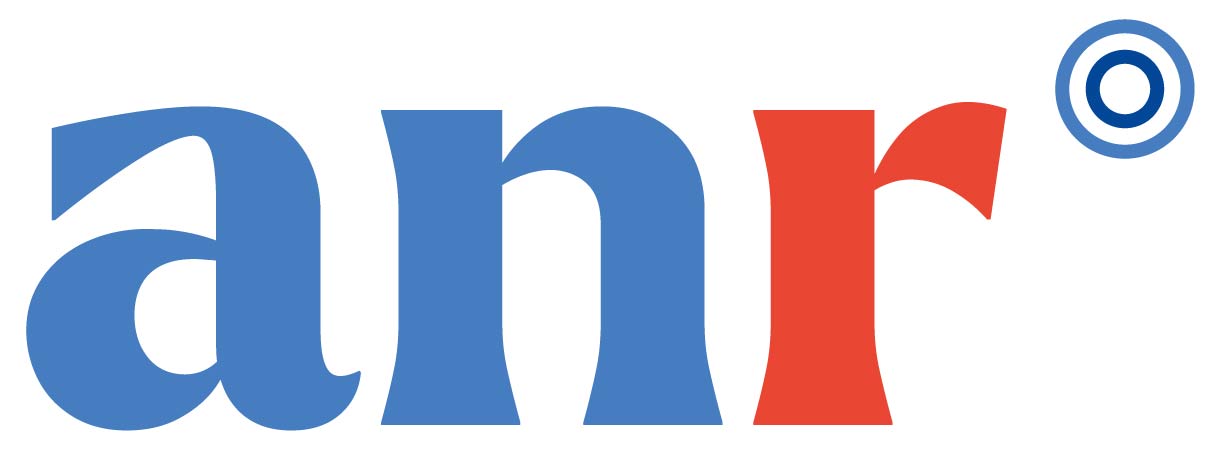}This work has been partly supported by the CERADOC project of the French National Agency for Research (ANR-25-CE23-3078).}

\nolinenumbers 

\EventNoEds{2}
\EventLongTitle{This article is submitted to JSAT}
\EventShortTitle{JSAT}
\EventAcronym{JSAT}
\EventYear{2026}
\EventDate{}
\EventLocation{}
\EventLogo{}
\SeriesVolume{VV(I)}
\ArticleNo{XX(Y)}
\Submitted{November 2026}

\usepackage{tikz}
\usetikzlibrary{trees, positioning}
\usetikzlibrary{shapes.geometric, arrows.meta, positioning, calc}
\usepackage{pgfplots}
\pgfplotsset{compat=1.18}
\usepgfplotslibrary{statistics}
\usetikzlibrary{external}
\usepackage{xspace}
\usepackage{mathtools}
\DeclarePairedDelimiterX{\norm}[1]{\lVert}{\rVert}{#1}

\usepackage{upgreek}
\usepackage{booktabs}
\usepackage[section]{placeins}

\definecolor{codeBackground}{rgb}{0.96,0.96,0.97}
\definecolor{codeKeyword}{rgb}{0.00,0.27,0.60}
\definecolor{codeType}{rgb}{0.00,0.45,0.45}
\definecolor{codeString}{rgb}{0.10,0.50,0.10}
\definecolor{codeComment}{rgb}{0.45,0.45,0.45}
\definecolor{codePrompt}{rgb}{0.00,0.20,0.50}
\lstdefinestyle{code}{
    keywordstyle=\color{codeKeyword}\bfseries,
    keywordstyle=[2]\color{codeType},
    stringstyle=\color{codeString},
    commentstyle=\color{codeComment}\itshape}
\lstdefinelanguage{Rust}{
    morekeywords={as,break,const,continue,crate,else,enum,false,fn,for,if,impl,in,let,loop,match,
                  mod,move,mut,pub,ref,return,self,Self,static,struct,super,trait,true,type,unsafe,
                  use,where,while},
    morekeywords=[2]{bool,usize,isize,u64,i64,String,Vec,Option,Some,None,Rc,File,AtomicBool,
                     Ordering,D4Reader,DecisionDNNFReader,ModelCounter,ModelEnumerator,
                     ParallelModelEnumerator,SemiringInteger,Assumptions,Box,Float,Literal,
                     Monoid,Result,Semiring,SemiringItemType},
    sensitive=true,
    morecomment=[l]{//},
    morecomment=[s]{/*}{*/},
    morestring=[b]"}
\lstdefinestyle{rust}{style=code,language=Rust}
\lstdefinestyle{c}{style=code,language=C,
    morekeywords=[2]{CModel,CDecisionDNNF,CModelEnumerationOptions,mpz_t,uint64_t}}
\lstdefinestyle{python}{style=code,language=Python}
\lstdefinestyle{cli}{moredelim=[l][\color{codePrompt}\bfseries]{\$}}
\lstdefinestyle{dfour}{keywordstyle=\color{codeKeyword}\bfseries,morekeywords={a,o,t,f},sensitive=true}

\newcommand{\dfour}{{\tt d4}\xspace}

\newcommand{\ctwod}{{\tt C2D}\xspace}
\newcommand{\dSharp}{{\tt Dsharp}\xspace}
\newcommand{\sharpSAT}{{\tt SharpSAT-TD}\xspace}

\newcommand{\cnf}{CNF\xspace}
\newcommand{\decdnnfrs}{{\tt decdnnf\_rs}\xspace}
\newcommand{\ddnnife}{{\tt ddnnife}\xspace}

\newcommand{\dDNNF}{d-DNNF\xspace}
\newcommand{\decDNNF}{decision-DNNF\xspace}

\newcommand{\cmdname}[1]{{\tt #1}}
\newcommand{\cliopt}[1]{{\tt {-}#1}}
\newcommand{\clioptl}[1]{{\tt {-}{-}#1}}

\begin{document}

\maketitle

\begin{abstract}
Industrial automated reasoning demands the rapid, repeated extraction of insights from complex formulas. 
Knowledge compilation into the Deterministic Decomposable Negation Normal Form (\dDNNF{}) addresses this by shifting the computational effort to an offline phase, after which many natively intractable tasks become polynomial-time operations.
We present \decdnnfrs{}, a performant framework for executing advanced reasoning queries directly on \dDNNF{} circuits.
The library provides unified support for Satisfiability, Model Counting, Disjoint Model Enumeration, Direct Access, and Uniform Sampling.
Crucially, \decdnnfrs{} handles dynamic contexts through implicit conditioning via weight propagation, avoiding the computational overhead of explicit graph modification.
It also incorporates dynamic smoothness tracking to maintain a compact memory footprint.
This article is the extended journal version of a tool paper presented at SAT 2026, which we extend in two directions.
First, we present a parallel model enumeration algorithm, in which threads repeatedly claim batches of consecutive model indices, jump to the first model of their batch through a direct access query, and enumerate the remainder of the batch sequentially.
Second, we generalize the counting engine to weighted model counting and, more broadly, to the evaluation of \dDNNF{} circuits over commutative semirings, while preserving both implicit conditioning and dynamic smoothness.
\end{abstract}

\section{Introduction~\label{sec:intro}}
Propositional logic provides the formal foundation for knowledge representation and reasoning in many areas of Artificial Intelligence~\cite{DBLP:books/daglib/0023546}.
Its utility is evident in diverse subfields such as Explainable AI (XAI)~\cite{DBLP:conf/lics/Darwiche23}, automated reasoning~\cite{DBLP:series/faia/336}, and decision support~\cite{DBLP:conf/cade/Plaisted15}.
However, the practical application of propositional logic is constrained by the inherent complexity of its core inference tasks: satisfiability (SAT) is $\mathsf{NP}$-complete~\cite{DBLP:conf/stoc/Cook71}, while counting problems such as $\#\mathsf{SAT}$ are $\#\mathsf{P}$-complete.
These complexity barriers often prevent the use of standard solvers in environments requiring real-time or low-latency responses, precisely the setting in which reasoning tools are most needed in practice.

Industrial requirements further emphasize this problem, as systems must often scale to massive problem instances under high query volumes.
A notable example is AWS's \emph{Zelkova} engine~\cite{DBLP:conf/cav/Rungta22}, which handles billions of daily verification queries.
Similarly, in the automotive industry, manufacturers such as Mercedes-Benz~\cite{DBLP:journals/aiedam/SinzKK03} and Toyota~\cite{ucla_toyota} must manage configuration spaces involving trillions of potential vehicle variants.
The challenge is even more pronounced in probabilistic reasoning for medical diagnosis or risk assessment using Bayesian and Markov networks~\cite{DBLP:books/daglib/0024906}.
In these domains, answering a single query often requires solving a $\#\mathsf{P}$-hard problem, which is computationally prohibitive for interactive use.
In all of these settings the underlying formula changes little from one query to the next, while the queries themselves --~consistency checks, counts, enumerations, samples~-- are issued repeatedly and under tight latency budgets.
This observation is the starting point of \emph{knowledge compilation}: if a formula is going to be queried many times, it pays off to invest computation once, offline, into a representation on which the recurring queries become cheap.

\emph{Knowledge Compilation} (KC) offers a principled approach to overcoming these bottlenecks~\cite{DBLP:journals/aicom/CadoliD97,DBLP:journals/amai/DarwicheM24}.
By shifting the computational effort to an offline phase, KC transforms propositional formulas into target representations that support polynomial-time queries.
The \emph{Deterministic Decomposable Negation Normal Form} (d-DNNF) is one such representation, particularly valued for making Weighted Model Counting (WMC) tractable.
The primary utility of d-DNNF in industrial contexts, from product configuration~\cite{DBLP:conf/ictai/AstesanaCF10,DBLP:conf/splc/OhGB19} to system verification~\cite{DBLP:conf/icse/BalutaCMS21}, is its ability to support repeated, efficient reasoning.
Practitioners in these fields require rapid execution of fundamental queries, including \emph{Satisfiability}, \emph{Model Enumeration}, \emph{Model Counting}, \emph{Direct Access}, and \emph{Uniform Sampling}.
While these tasks are intractable on raw \cnf{} formulas, they become efficient operations once the formula is compiled into a \dDNNF{}.
Yet a compiler alone does not solve the practitioner's problem: it produces a circuit, not an answer, and the effort of turning that circuit into fast, correct, and reusable query support falls on downstream software.
This gap between having a compiled \dDNNF{} and being able to query it easily, from a variety of host languages and under changing evidence, motivates the design of a dedicated reasoning engine.

In this paper, we present \decdnnfrs{}, a reasoner that answers queries on \dDNNF{} circuits.
\decdnnfrs{} is implemented in Rust, for memory safety and execution speed, and is made of a library and a command-line interface (CLI).
While the CLI provides a convenient entry point for standard queries, the library is designed for direct integration into performance-critical applications.
To facilitate its use across different ecosystems, we provide both C and Python bindings, allowing developers to use the reasoning engine within broader software pipelines.
All the queries rely on two mechanisms.
The first one, \emph{implicit conditioning}, takes the evidence into account during the traversals of the circuit, by ignoring the edges whose literals it falsifies, instead of building the conditioned circuit, so that the circuit is loaded once and successive queries under different evidence sets require no copy or modification of it.
The second one, \emph{dynamic smoothness}, computes once, for each edge leaving an OR gate, the set of variables that would have to be added to it to make the gate smooth, and accounts for these variables during the queries instead of smoothing the circuit.
\decdnnfrs{} shares similarities with the existing \ddnnife{}~\cite{DBLP:journals/tosem/SundermannRHTS24} tool, but dynamic smoothness gives it a key advantage.
The queries that require smoothness are answered without increasing the size of the circuit.
More significantly, dynamic smoothness opens the door to specialized algorithms such as partial model enumeration~\cite{DBLP:conf/kr/LagniezL24}.

The conference version of \decdnnfrs{} left aside two aspects that become critical as soon as the tool is used at scale.

The first aspect is the cost of model enumeration.
Although \dDNNF{} supports enumeration with polynomial delay~\cite{DBLP:journals/amai/DarwicheM24}, the number of models is typically exponential in the number of variables, so that the overall enumeration time is dominated by the size of the output.
Enumeration is, however, naturally amenable to parallelism once direct access is available: since the $k$-th model can be retrieved in polynomial time, the model space can be split into ranges of indices that are enumerated independently, the only interaction between threads being the distribution of these ranges.

The second aspect is the expressiveness of the counting queries.
Many applications, most notably probabilistic inference in Bayesian networks~\cite{DBLP:conf/aaai/SangBK05,DBLP:journals/ai/ChaviraD08}, are not interested in the number of models of a formula but in their total weight, each literal being associated with a weight.
Weighted model counting is itself an instance of a more general scheme, \emph{algebraic model counting}~\cite{DBLP:journals/japll/KimmigBR17}, in which the circuit is evaluated over a commutative semiring: satisfiability, model counting, weighted model counting, or the computation of a most probable explanation then only differ by the choice of the semiring.
This scheme is already implicit in \decdnnfrs{}, whose implicit conditioning amounts to evaluating the circuit with zero weights on the falsified literals, but the conference version only instantiated it for model counting, i.e., for the counting semiring.

This article is the extended journal version of a tool paper that appeared at the 29th International Conference on Theory and Applications of Satisfiability Testing (SAT~2026)~\cite{LagniezLonca:SAT2026}.
It addresses the two aspects above through the following contributions:
\begin{itemize}
    \item We describe the parallel model enumeration algorithm of \decdnnfrs{} (Section~\ref{sec:parallel}), in which threads repeatedly claim batches of consecutive model indices, jump to the first model of their batch through a direct access query, and enumerate the remainder of the batch sequentially.
    \item We generalize the counting engine to the evaluation of \dDNNF{} circuits over commutative semirings (Section~\ref{sec:semiring}), which covers weighted model counting, and show how implicit conditioning and dynamic smoothness carry over to this setting.
\end{itemize}
In addition, relative to the conference version, we give a more detailed and self-contained account of the theoretical foundations underlying \decdnnfrs{} (Section~\ref{sec:prelim}), spell out the query algorithms and their interaction with implicit conditioning and dynamic smoothness in greater depth (Section~\ref{sec:queries}), expand the description of the tool's architecture, interfaces, and engineering choices (Section~\ref{sec:decdnnfrs}), and evaluate the efficiency of all the queries on a large set of benchmarks (Section~\ref{sec:experiments}).
In particular, worked usage examples for all four interfaces --~CLI, Rust library, C bindings, and Python bindings~-- that were only sketched in the conference paper are given along with the presentation of the corresponding queries and interfaces.

The remainder of this paper is organized as follows.
Section~\ref{sec:prelim} introduces the core concepts of knowledge compilation and the \dDNNF{} language.
Section~\ref{sec:queries} details the reasoning queries supported by \decdnnfrs{} and discusses their underlying algorithmic implementations.
Section~\ref{sec:parallel} presents the parallel enumeration algorithm, and Section~\ref{sec:semiring} the generalization of the counting engine to commutative semirings.
Section~\ref{sec:decdnnfrs} provides a comprehensive overview of the tool itself, covering its modular system architecture, command-line interface (CLI) capabilities, and the integration of its C and Python bindings.
Section~\ref{sec:experiments} reports an experimental evaluation of the queries.
Finally, Section~\ref{sec:conclu} concludes the paper and outlines promising directions for future work.

\section{Preliminaries~\label{sec:prelim}}
We assume a standard propositional framework $\mathcal{L}_{\mathcal{P}}$ defined over a finite set of atoms $\mathcal{P}$, utilizing the conventional connectives $(\land, \lor, \to, \leftrightarrow, \neg)$ under classical semantics. 
For any formula $\Sigma \in \mathcal{L}_{\mathcal{P}}$, we denote the set of variables appearing in it as $\mathit{Var}(\Sigma)$. 
Given a finite set of variables $X$, the set of all possible Boolean assignments is denoted by ${\{0, 1\}}^{X}$. 
Each formula $\Sigma$ represents a Boolean function $f: {\{0,1\}}^{|\mathit{Var}(\Sigma)|} \to \{0,1\}$.

An assignment that satisfies $\Sigma$ (mapping to 1) is a \emph{model}, and the set containing all such models is denoted $\mathcal{M}(\Sigma)$. 
Two formulas $\Sigma_1$ and $\Sigma_2$ are considered logically equivalent ($\Sigma_1 \equiv \Sigma_2$) if they share the same model set, $\mathcal{M}(\Sigma_1) = \mathcal{M}(\Sigma_2)$. 
Entailment, $\Sigma_1 \models \Sigma_2$, holds if $\mathcal{M}(\Sigma_1) \subseteq \mathcal{M}(\Sigma_2)$. 
The constants $\bot$ and $\top$ represent the unsatisfiable and tautological cases, respectively.

A \emph{literal} $\ell$ is either a variable $x$ or its negation $\neg x$, with $\mathit{Var}(\ell)$ identifying its atom and ${\sim}\ell$ denoting its logical complement.
For a set of literals $L$, we write ${\sim}L = \{{\sim}\ell \mid \ell \in L\}$ and $\mathit{Var}(L) = \{\mathit{Var}(\ell) \mid \ell \in L\}$; $L$ is \emph{consistent} if it does not contain both a literal and its complement.
Assignments are treated as consistent sets of literals.
We distinguish \emph{total assignments}, covering all variables in $\mathcal{P}$, from \emph{partial} ones.
Given an assignment $\omega$ and a set of variables $X$, the \emph{projection} of $\omega$ onto $X$ is $\omega|_X = \{\ell \in \omega \mid \mathit{Var}(\ell) \in X\}$.

Unless stated otherwise, models are total assignments, and $\norm{\Sigma} = |\mathcal{M}(\Sigma)|$ denotes the \emph{model count} of $\Sigma$.
When the models of $\Sigma$ have to be considered over a set of variables $X$ with $\mathit{Var}(\Sigma) \subseteq X \subseteq \mathcal{P}$, we write $\mathcal{M}_X(\Sigma)$ and $\norm{\Sigma}_X$.
Since the variables of $X \setminus \mathit{Var}(\Sigma)$ can be freely assigned, we have, for any such $X$:
\begin{equation}\label{eq:freeVars}
    \norm{\Sigma}_X = 2^{|X \setminus \mathit{Var}(\Sigma)|} \cdot \norm{\Sigma}_{\mathit{Var}(\Sigma)}.
\end{equation}
This identity is at the core of the dynamic smoothness mechanism of \decdnnfrs{} (Section~\ref{sec:queries}).

The \emph{conditioning} of $\Sigma$ by a literal $\ell$, denoted $\Sigma[\ell]$, is the result of substituting the corresponding variable with its truth value and simplifying the formula using standard Boolean identities (e.g., $\top \land \Gamma \equiv \Gamma$) until reaching a fixed point.
This operation generalizes to a consistent set of literals $S$, where $\Sigma[S]$ is the result of successive conditioning on each element of $S$.
Throughout the paper, conditioning is used to answer queries under a set of evidence literals $E$; in this context, we slightly abuse notation and write $\mathcal{M}(\Sigma[E])$ for the set of models of $\Sigma$ that extend $E$, that is, $\mathcal{M}(\Sigma \land \bigwedge_{\ell \in E} \ell)$, so that $\norm{\Sigma[E]}$ counts the models of $\Sigma$ that are consistent with the evidence.

A formula in \emph{Conjunctive Normal Form} (CNF) is a set of clauses, where each clause is a set of literals interpreted as a disjunction.
For a CNF formula $\Sigma$ and a consistent set of literals $S$, $\Sigma[S]$ is obtained by removing the clauses that contain a literal of $S$ and by removing the literals of ${\sim}S$ from the remaining clauses.

\begin{example}\label{ex:running}
Consider the CNF formula $\Psi = \{a \lor b, \neg a \lor \neg b, a \lor c \lor d, b \lor c \lor d\}$ with $\mathit{Var}(\Psi) = \{a,b,c,d\}$.
\end{example}

\subsection{d-DNNF Representation}

The \emph{Deterministic Decomposable Negation Normal Form} (d-DNNF) is a Boolean circuit fragment represented as a rooted Directed Acyclic Graph (DAG) $\langle \mathcal{V}, \mathcal{E} \rangle$. 
The leaves of the DAG are labeled with literals or the constants $\top, \bot$. Internal nodes are either \emph{decomposable} $\land$ gates or \emph{deterministic} $\lor$ gates. 
An AND gate $N = \bigwedge N_i$ satisfies decomposability if the variables in the sub-circuits of its children are pairwise disjoint. 
An OR gate $N = \bigvee N_i$ satisfies determinism if its children are pairwise logically inconsistent. 
The size $|\Sigma| = |\mathcal{V}| + |\mathcal{E}|$ of a circuit is its number of nodes plus its number of edges. As a language, d-DNNF is universal and can represent any propositional theory~\cite{Darwiche02a}.

Most modern compilers (such as \ctwod~\cite{Darwiche04}, \dSharp~\cite{MuiseMBH12}, \dfour~\cite{LagniezM17}, and \sharpSAT~\cite{KieselE23}) produce a specialized form known as \emph{decision-DNNF}. 
In this variant, deterministic OR gates are structured as decision nodes $\mathit{ite}(x, N_1, N_2)$, where the decision variable $x$ is absent from the sub-circuits $N_1$ and $N_2$. 
These decomposable decision graphs~\cite{FargierM06} can be converted to d-DNNF in linear time by replacing each $\mathit{ite}$ node with the fragment $(\neg x \land N_1) \lor (x \land N_2)$.

In the following, we identify each node $N$ of a circuit with the sub-circuit rooted at $N$, and we write $\mathit{Var}(N)$, $\mathcal{M}(N)$, and $N \models \alpha$ accordingly.
In particular, $\norm{N}_{\mathit{Var}(N)}$ denotes the number of models of the sub-circuit rooted at $N$ over its own variables.
A \dDNNF{} is \emph{smooth} if, for every OR gate $N = \bigvee N_i$, all the children have the same set of variables, i.e., $\mathit{Var}(N_i) = \mathit{Var}(N)$ for every $i$~\cite{Darwiche02a}.
Any \dDNNF{} can be made smooth by conjoining each child $N_i$ with the tautologies $(x \lor \neg x)$ for $x \in \mathit{Var}(N) \setminus \mathit{Var}(N_i)$, but this transformation may increase the size of the circuit by a factor proportional to the number of variables.

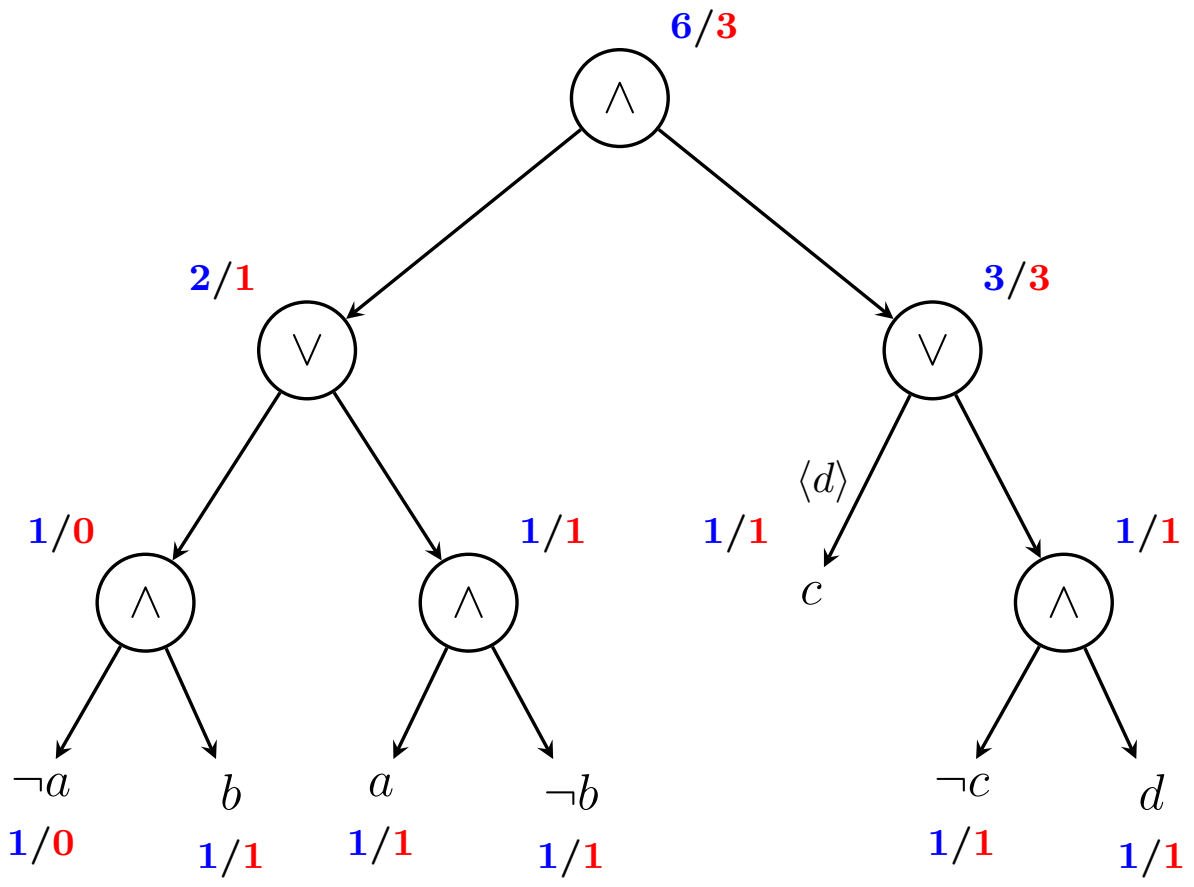
\begin{figure}
    \centering
\scalebox{0.8}{
\begin{tikzpicture}[
    >=stealth,
    node distance=1.5cm and 1cm,
    gate/.style={circle, draw, thick, minimum size=8mm, inner sep=0pt, font=\Large},
    leaf/.style={draw=none, font=\Large},
    mclabel/.style={font=\small\bfseries} 
]

\node[gate, label={[mclabel]above right:\textcolor{blue}{6}/\textcolor{red}{3}}] (root) {$\land$};

\node[gate, label={[mclabel]above left:\textcolor{blue}{2}/\textcolor{red}{1}}] (or1) [below left=1.5cm and 2cm of root] {$\lor$};
\node[gate, label={[mclabel]above right:\textcolor{blue}{3}/\textcolor{red}{3}}] (or2) [below right=1.5cm and 2cm of root] {$\lor$};

\node[gate, label={[mclabel]above left:\textcolor{blue}{1}/\textcolor{red}{0}}] (and1) [below left=1.5cm and 0.75cm of or1] {$\land$};
\node[gate, label={[mclabel]above right:\textcolor{blue}{1}/\textcolor{red}{1}}] (and2) [below right=1.5cm and 0.75cm of or1] {$\land$};

\node[leaf, label={[mclabel]above left:\textcolor{blue}{1}/\textcolor{red}{1}}] (c) [below left=1.5cm and 0.5cm of or2] {$c$};
\node[gate, label={[mclabel]above right:\textcolor{blue}{1}/\textcolor{red}{1}}] (and3) [below right=1.5cm and 0.5cm of or2] {$\land$};

\node[leaf, label={[mclabel]below:\textcolor{blue}{1}/\textcolor{red}{0}}] (na) [below left=1cm and 0.2cm of and1] {$\neg a$};
\node[leaf, label={[mclabel]below:\textcolor{blue}{1}/\textcolor{red}{1}}] (b)  [below right=1cm and 0.2cm of and1] {$b$};
\node[leaf, label={[mclabel]below:\textcolor{blue}{1}/\textcolor{red}{1}}] (a)  [below left=1cm and 0.2cm of and2] {$a$};
\node[leaf, label={[mclabel]below:\textcolor{blue}{1}/\textcolor{red}{1}}] (nb) [below right=1cm and 0.2cm of and2] {$\neg b$};

\node[leaf, label={[mclabel]below:\textcolor{blue}{1}/\textcolor{red}{1}}] (nc) [below left=1cm and 0.2cm of and3] {$\neg c$};
\node[leaf, label={[mclabel]below:\textcolor{blue}{1}/\textcolor{red}{1}}] (d)  [below right=1cm and 0.2cm of and3] {$d$};

\draw[->, thick] (root) -- (or1);
\draw[->, thick] (root) -- (or2);

\draw[->, thick] (or1) -- (and1);
\draw[->, thick] (or1) -- (and2);
\draw[->, thick] (and1) -- (na);
\draw[->, thick] (and1) -- (b);
\draw[->, thick] (and2) -- (a);
\draw[->, thick] (and2) -- (nb);

\draw[->, thick] (or2) -- node[left] {$\langle d \rangle$} (c);
\draw[->, thick] (or2) -- (and3);
\draw[->, thick] (and3) -- (nc);
\draw[->, thick] (and3) -- (d);

\end{tikzpicture}
}

\caption{
    An equivalent d-DNNF representation of the formula $\Psi$ from Example~\ref{ex:running}.
    The model counts at each node are displayed as \textcolor{blue}{unconditioned}\,/\,\textcolor{red}{conditioned}, where the red values reflect the conditioning on the evidence $E = \{a\}$.
    The variables enclosed in $\langle \cdot \rangle$ denote the variables that are free for an outgoing disjunction edge but not for the other.
    \label{fig:dDNNF}
}
\end{figure}

\begin{example}[Ex.~\ref{ex:running} cont.]\label{ex:dDNNF}
An equivalent \dDNNF{} representation for $\Psi$ is given by $\Phi = ((\neg a \land b) \lor (a \land \neg b)) \land (c \lor (\neg c \land d))$. 
The \dDNNF{} corresponding to $\Phi$ is depicted in Figure~\ref{fig:dDNNF}.
\end{example}

The \dDNNF{} language is a highly expressive general framework that strictly encompasses several well-known tractable subclasses, such as Sentential Decision Diagrams (SDD)~\cite{DBLP:conf/ijcai/Darwiche11} and Ordered Binary Decision Diagrams (OBDD)~\cite{DBLP:journals/tc/Bryant86}. 
Because these languages maintain the core structural properties of decomposability and determinism, \decdnnfrs{} is fully capable of executing queries on them, provided the circuits are serialized into a compatible representation.

To ensure broad compatibility, \decdnnfrs{} parses a standard, plain-text circuit format originally popularized by the \dfour{} compiler (and maintained in its recent iteration, \texttt{d4v2}). 
This format specifies the \dDNNF{} as a Directed Acyclic Graph (DAG) using a simple, line-by-line topological description, and is fully documented at \url{https://github.com/jm62300/d4/blob/main/c++/compiler/README.md}.
In this format, literals are not represented by leaves but are attached to the edges of the circuit, so that the nodes are restricted to AND gates, OR gates, and the two constants.
Each node is declared on a line made of a character giving its type, followed by its index and a terminating $0$: \texttt{t~$i$~0} and \texttt{f~$i$~0} declare the constants $\top$ and $\bot$, \texttt{a~$i$~0} declares a decomposable AND gate, and \texttt{o~$i$~0} declares an OR gate.
The root is the node of index $1$ and must be declared first.
Each edge is then described by a line \texttt{$p$~$c$~$\ell_1$~$\ldots$~$\ell_k$~0}, where $p$ is the index of the parent node, $c$ the index of the child node, and $\ell_1, \ldots, \ell_k$ ($k \geq 0$) are literals in the DIMACS convention, i.e., nonzero integers whose sign gives the polarity.
Such an edge $e$ is labeled with the consistent set of literals $L(e) = \{\ell_1, \ldots, \ell_k\}$, none of which occurs in the sub-circuit rooted at $c$, and stands for the sub-circuit $c \land \bigwedge_{\ell \in L(e)} \ell$.

The OR gates produced by \dfour{} are of two kinds.
A \emph{binary} OR gate encodes a decision node $\mathit{ite}(x, N_1, N_2)$: it has two outgoing edges, labeled respectively with $\neg x$ and $x$, together with the literals that unit propagation derived after the decision.
A \emph{unary} OR gate has a single outgoing edge, and is used to attach unit literals to a sub-circuit, for instance the literals implied by the whole formula at the root.
In the files produced by \dfour{}, only the edges leaving OR gates (\emph{branches}) carry literals, while the edges leaving AND gates are unlabeled; \decdnnfrs{} accepts labels on both kinds of edges.
This edge-labeled representation is more succinct than the leaf-based one, since a term of arbitrary length is represented by a single labeled edge pointing to the $\top$ node; it is also the representation manipulated internally by \decdnnfrs{}.
Since an edge may carry many literals, the size of an edge-labeled circuit must account for them: it is $|\Sigma| = |\mathcal{V}| + |\mathcal{E}| + \sum_{e \in \mathcal{E}} |L(e)|$, which coincides with the size of a leaf-based circuit, whose edges carry no literals.

\begin{figure}[t]
\centering
\begin{minipage}[c]{0.3\textwidth}
\begin{lstlisting}[style=dfour,basicstyle=\small\ttfamily,frame=single,numbers=none]
a 1 0
o 2 0
o 3 0
t 4 0
1 2 0
1 3 0
2 4 -1 2 0
2 4 1 -2 0
3 4 3 0
3 4 -3 4 0
\end{lstlisting}
\end{minipage}
\hfill
\begin{minipage}[c]{0.6\textwidth}
\centering
\scalebox{0.8}{
\begin{tikzpicture}[
    >=stealth,
    gate/.style={circle, draw, thick, minimum size=8mm, inner sep=0pt, font=\Large},
    idx/.style={font=\small, red},
    lbl/.style={font=\small, fill=white, inner sep=1pt}
]
\node[gate] (n1) at (0,0) {$\land$};
\node[idx, above right=0pt of n1] {$1$};
\node[gate] (n2) at (-2.5,-2) {$\lor$};
\node[idx, above left=0pt of n2] {$2$};
\node[gate] (n3) at (2.5,-2) {$\lor$};
\node[idx, above right=0pt of n3] {$3$};
\node[gate] (n4) at (0,-5) {$\top$};
\node[idx, below=2pt of n4] {$4$};

\draw[->, thick] (n1) -- (n2);
\draw[->, thick] (n1) -- (n3);
\draw[->, thick] (n2) to[out=-110, in=180] node[lbl, left, pos=0.4] {$\neg a, b$} (n4);
\draw[->, thick] (n2) to[out=-30, in=125] node[lbl, right, pos=0.35] {$a, \neg b$} (n4);
\draw[->, thick] (n3) to[out=-150, in=55] node[lbl, left, pos=0.35] {$c$} (n4);
\draw[->, thick] (n3) to[out=-70, in=0] node[lbl, right, pos=0.4] {$\neg c, d$} (n4);
\end{tikzpicture}
}
\end{minipage}
\caption{The \dDNNF{} $\Phi$ of Example~\ref{ex:dDNNF} in the \dfour{} format (left), and the corresponding edge-labeled circuit (right), where node indices are given in red and edges are labeled with their sets of literals.\label{fig:d4format}}
\end{figure}
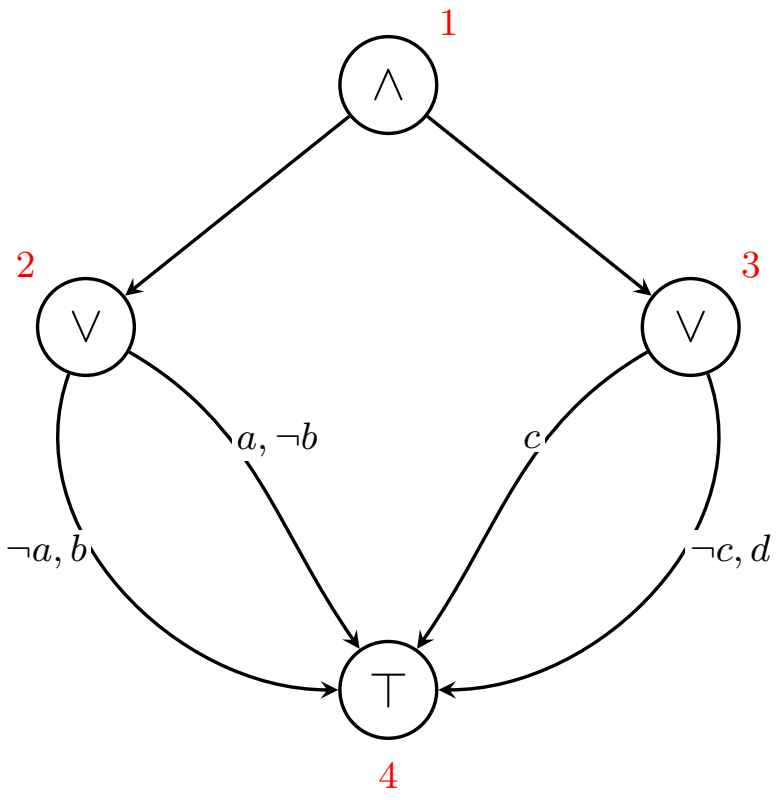

\begin{example}[Ex.~\ref{ex:dDNNF} cont.]\label{ex:d4format}
Let us number the variables of $\Psi$ as $a = 1$, $b = 2$, $c = 3$, and $d = 4$.
Figure~\ref{fig:d4format} gives the encoding of the \dDNNF{} $\Phi$ of Figure~\ref{fig:dDNNF} in the \dfour{} format, together with the corresponding edge-labeled circuit.
The root (node~$1$) is the AND gate of $\Phi$.
Node~$2$ is the decision node on $a$: its two branches, labeled with $\{\neg a, b\}$ and $\{a, \neg b\}$, both point to the $\top$ node~$4$, which represents the terms $\neg a \land b$ and $a \land \neg b$ without any internal node.
Similarly, node~$3$ is the decision node on $c$, whose branches are labeled with $\{c\}$ and $\{\neg c, d\}$.
The whole circuit thus uses four nodes, six edges, and seven literals, for a size of 17, whereas its leaf-based counterpart of Figure~\ref{fig:dDNNF} uses thirteen nodes and twelve edges, for a size of 25.
\end{example}

By standardizing on this syntax, \decdnnfrs{} can seamlessly ingest and process compiled artifacts not only from \dfour{}, but also from other modern knowledge compilers that adhere to this structural format, including translated SDDs and OBDDs.

Ultimately, the practical appeal of the \dDNNF{} language stems from its computational efficiency for automated reasoning, rendering several typically hard queries tractable. 
Specifically, fundamental operations such as checking satisfiability, applying conditioning, and performing model counting~\cite{Darwiche02a} operate in linear time relative to the circuit size. 
Furthermore, the representation supports advanced algorithms for direct access~\cite{CarmeliTGKR23,DBLP:journals/tods/BringmannCM25}, uniform sampling~\cite{SharmaGRM18}, and model enumeration with polynomial delay~\cite{DBLP:journals/amai/DarwicheM24}.

\subsection{Commutative Semirings and Algebraic Model Counting}

Several of the queries considered in this paper can be uniformly described as the evaluation of a circuit over a commutative semiring~\cite{DBLP:journals/japll/KimmigBR17}.
A \emph{commutative semiring} is a tuple $\mathcal{S} = (S, \oplus, \otimes, e^{\oplus}, e^{\otimes})$ such that $(S, \oplus, e^{\oplus})$ and $(S, \otimes, e^{\otimes})$ are commutative monoids, $\otimes$ distributes over $\oplus$, and $e^{\oplus}$ is absorbing for $\otimes$, i.e., $a \otimes e^{\oplus} = e^{\oplus}$ for every $a \in S$.
A semiring is \emph{idempotent} if $a \oplus a = a$ for every $a \in S$.
A \emph{weight function} $w$ maps each literal over $\mathcal{P}$ to an element of $S$.

\begin{definition}[Algebraic Model Counting~\cite{DBLP:journals/japll/KimmigBR17}]
Given a formula $\Sigma$, a commutative semiring $\mathcal{S}$, and a weight function $w$, the \emph{algebraic model count} of $\Sigma$ is
\[
    \mathit{AMC}(\Sigma, \mathcal{S}, w) = \bigoplus_{\omega \in \mathcal{M}(\Sigma)} \; \bigotimes_{\ell \in \omega} w(\ell).
\]
\end{definition}

Table~\ref{tab:semirings} lists the semirings that are relevant to this paper.
With the Boolean semiring and a constant weight function equal to $\top$, $\mathit{AMC}$ decides satisfiability; with the semiring of natural numbers and a constant weight function equal to $1$, it computes the model count $\norm{\Sigma}$.
With non-negative real weights, it computes the \emph{weighted model count} of $\Sigma$~\cite{DBLP:conf/aaai/SangBK05,DBLP:journals/ai/ChaviraD08}, which corresponds to the probability of $\Sigma$ when $w(x) + w(\neg x) = 1$ for every variable $x$.
Finally, with the max-times semiring, it computes the weight of a most probable model of $\Sigma$, and with the min-plus (tropical) semiring, the cost of a cheapest model.

\begin{table}[t]
\centering
\begin{tabular}{l l c c c c l}
\toprule
Name & $S$ & $\oplus$ & $\otimes$ & $e^{\oplus}$ & $e^{\otimes}$ & Query \\
\midrule
Boolean & $\{\bot, \top\}$ & $\lor$ & $\land$ & $\bot$ & $\top$ & Satisfiability \\
Counting & $\mathbb{N}$ & $+$ & $\times$ & $0$ & $1$ & Model counting \\
Probability & $\mathbb{R}_{\geq 0}$ & $+$ & $\times$ & $0$ & $1$ & Weighted model counting \\
Max-times & $\mathbb{R}_{\geq 0}$ & $\max$ & $\times$ & $0$ & $1$ & Most probable model \\
Min-plus & $\mathbb{R} \cup \{+\infty\}$ & $\min$ & $+$ & $+\infty$ & $0$ & Cheapest model \\
\bottomrule
\end{tabular}
\caption{Commutative semirings considered in this paper and the queries they implement. The Boolean, max-times, and min-plus semirings are idempotent.\label{tab:semirings}}
\end{table}

The definition of $\mathit{AMC}$ sums over the models of $\Sigma$, which are exponentially many in general.
On a \dDNNF{}, however, it can be computed by a single bottom-up traversal in which literals are replaced by their weights, AND gates by $\otimes$, and OR gates by $\oplus$; decomposability guarantees the correctness of the products, while determinism guarantees that no model is counted twice (a requirement that can be dropped for idempotent semirings).
As for model counting, this evaluation also requires the circuit to be smooth, unless the weight function is \emph{neutral}, i.e., $w(x) \oplus w(\neg x) = e^{\otimes}$ for every variable $x$~\cite{DBLP:journals/japll/KimmigBR17}.
Section~\ref{sec:semiring} shows how \decdnnfrs{} performs this evaluation without smoothing the circuit, and how implicit conditioning carries over to arbitrary semirings.

\section{Queries Handled by \decdnnfrs~\label{sec:queries}}
The practical appeal of \dDNNF{} lies in its ability to solve complex reasoning tasks efficiently~\cite{DBLP:journals/amai/DarwicheM24}.
In industrial contexts, such as product configuration or probabilistic inference, practitioners require the rapid extraction of insights from dynamic data. 
Consequently, it is often necessary to query the \dDNNF{} representation multiple times under varying contexts by conditioning the formula $\Phi$ on a set of evidence literals $E$. 
While the \dDNNF{} language is theoretically closed under conditioning, meaning the logically restricted formula $\Phi[E]$ remains a valid \dDNNF{}, explicitly modifying the graph structure for every new query is computationally inefficient. 
Instead, practical implementations achieve conditioning implicitly by assigning a weight of zero to any literal falsified by the evidence $E$.
In the edge-labeled representation used by \decdnnfrs{} (Section~\ref{sec:prelim}), this amounts to ignoring every edge $e$ whose label $L(e)$ contains a literal of ${\sim}E$: such an edge contributes the neutral element of the disjunction (e.g., $0$ for counting) to its parent.
This approach effectively abstracts the computation into the algebraic framework of Section~\ref{sec:prelim}, where the \dDNNF{} is evaluated over a semiring tailored to the target query (Table~\ref{tab:semirings}): the Boolean semiring for satisfiability, the counting semiring for model counting, and, as discussed in Section~\ref{sec:semiring}, other semirings for weighted queries.
As a result, it enables lightweight, repeated query execution without incurring the overhead of rewriting or duplicating the circuit.

\begin{example}[Ex.~\ref{ex:dDNNF} cont.]
In the \dDNNF{} depicted in Figure~\ref{fig:dDNNF}, the standard model count (represented by the blue integers) is computed by assigning a default weight of $1$ to every literal leaf, corresponding to an empty evidence set ($E = \emptyset$). 
If the formula is instead conditioned on the evidence $E = \{a\}$ (red integers), the weight of the leaf $\neg a$ is dynamically set to $0$. 
During the bottom-up evaluation pass, this zero weight naturally propagates, effectively pruning any branch containing $\neg a$ and yielding the conditioned model count without altering the underlying DAG structure.
\end{example}

Building upon this lightweight conditioning mechanism, \decdnnfrs{} leverages the structural properties of the \dDNNF{} to execute a variety of complex reasoning tasks. 
Specifically, the framework focuses on five primary queries, all of which can be evaluated seamlessly under a given evidence set $E$.
Except for satisfiability, these queries require the \dDNNF{} to be smooth (Section~\ref{sec:prelim}), and the smoothing transformation may significantly increase the size of the circuit.
To avoid this overhead, \decdnnfrs{} handles smoothness dynamically~\cite{DBLP:conf/kr/LagniezL24}.
When the formula is loaded, \decdnnfrs{} computes, for every OR gate $N$ and every outgoing edge $e$ of $N$ to a child $M$, the set of \emph{free variables} $F(e) = \mathit{Var}(N) \setminus (\mathit{Var}(M) \cup \mathit{Var}(L(e)))$ of that edge, i.e., the variables that would have to be added to $e$ to make $N$ smooth; it also computes the set $F_{\mathit{root}} = \mathcal{P} \setminus \mathit{Var}(\Phi)$ of the variables that do not occur in the circuit at all.
These sets are represented by the $\langle \cdot \rangle$ labels in Figure~\ref{fig:dDNNF}, and are stored only for the edges on which they are nonempty.
The queries then take these variables into account on the fly, only when they need to: by Equation~\eqref{eq:freeVars}, a model count is multiplied by $2^{|F(e)|}$ when crossing the edge $e$, whereas the enumeration and direct access procedures assign the variables of $F(e)$ explicitly.
Under an evidence set $E$, the variables of $F(e) \cap \mathit{Var}(E)$ are fixed by the evidence, so that only the variables of $F(e) \setminus \mathit{Var}(E)$ remain free.
Since the queries process these variables, they are counted in the size of the circuit: in the remainder of the paper, the size of a circuit $\Phi$ is $|\Phi| = |\mathcal{V}| + |\mathcal{E}| + \sum_{e \in \mathcal{E}} (|L(e)| + |F(e)|)$, with $F(e) = \emptyset$ for the edges leaving AND gates.
For instance, the circuit $\Phi$ of Figure~\ref{fig:d4format} has a size of 18, since the edge of node~$3$ labeled with $c$ has the free variable $d$.

\subparagraph*{Satisfiability} 

Determining whether a formula is consistent under a given context (i.e., if $\mathcal{M}(\Phi[E]) \neq \emptyset$) is a fundamental check. 
While $\mathsf{NP}$-complete for \cnf{} formulas, this task is easy on a \dDNNF{}. 
Note that an unsatisfiable \dDNNF{} is not necessarily reduced to the constant $\bot$: for instance, an AND gate with a child $\bot$, or an OR gate all of whose children are unsatisfiable, is a valid but unsatisfiable \dDNNF{}.
Some compilers, such as \dfour{}, rely on a SAT solver during compilation and therefore never produce unsatisfiable sub-circuits other than $\bot$ itself, so that the circuits they produce are satisfiable as soon as they differ from $\bot$.
\decdnnfrs{} does not rely on this property, since it processes circuits produced by other tools, and since it no longer holds once the circuit is conditioned on $E$.
Satisfiability can be decided by a single bottom-up traversal, in time linear in the size of the circuit.
Leaves (or, in the edge-labeled representation, edges) falsified by $E$ evaluate to $0$ (or $\bot$), while consistent ones evaluate to $1$ (or $\top$).
These values propagate upward according to classical Boolean semantics: a decomposable $\land$ gate evaluates to $1$ if and only if all its children evaluate to $1$, whereas a deterministic $\lor$ gate evaluates to $1$ if at least one child evaluates to $1$, and the conditioned formula is satisfiable if and only if the root evaluates to $1$.

\decdnnfrs{} uses a lazier procedure, which looks for a model extending $E$ and decides satisfiability as a by-product.
It performs a depth-first search from the root, which explores all the outgoing edges of an AND gate, and those of an OR gate one after the other until one of them leads to a model.
An edge labeled with a literal falsified by $E$ is never crossed, and the literals labeling the crossed edges are collected into the model.
A node from which no model can be found is marked as unsatisfiable and never explored again.
When the search succeeds, the variables left unassigned, including the free variables of the crossed edges, are set according to $E$, and arbitrarily if they do not occur in it.
Since the search stops at the first model found, it usually explores only a small part of the circuit, and is in practice much faster than a full traversal (Section~\ref{sec:experiments}).
Finally, since a formula $\Phi$ entails a clause $\alpha$ if and only if $\Phi[{\sim}\alpha]$ is unsatisfiable, the same procedure decides clause entailment.

\begin{example}[Ex.~\ref{ex:dDNNF} cont.]
The formula $\Phi$ is satisfiable under an empty evidence set, but it becomes unsatisfiable under the evidence $E = \{a, b\}$.
On the \dDNNF{} of Figure~\ref{fig:dDNNF}, the bottom-up traversal sets the leaves $\neg a$ and $\neg b$ to $0$, which propagates upward to evaluate the left $\lor$ gate to $0$, and then the root.
The depth-first search reaches the same conclusion without exploring the right $\lor$ gate: it starts from the root $\land$ gate and explores its left child, whose two children are $\land$ gates with a child falsified by $E$, namely $\neg a$ and $\neg b$; the left $\lor$ gate is thus marked as unsatisfiable, and so is the root.
Under the evidence $E = \{a, \neg c\}$, the search instead crosses the second child of each $\lor$ gate, which yields the model $\{a, \neg b, \neg c, d\}$.
\end{example}

In the command-line application, this query is answered by the \cmdname{compute-model} command, which prints a model extending the evidence given by the \cliopt{a} option, if any.
As in the output of SAT solvers, the line starting with \texttt{s} gives the status of the formula, and each model is printed on a line starting with \texttt{v}, as a list of DIMACS literals terminated by a \texttt{0}.
In the following listings, the file \texttt{phi.nnf} contains the circuit $\Phi$ in the \dfour{} format (Figure~\ref{fig:d4format}), and, for readability, the lines starting with \texttt{!} are not printed.\footnote{These lines are log messages, printed on the standard output along with the results: they report the version of \decdnnfrs{}, the machine on which it runs, statistics about the input circuit (numbers of variables, nodes, and edges), and the time spent by each step. They can be disabled by setting the \clioptl{logging-level} option to \texttt{off}.}

\noindent\begin{minipage}{\linewidth}
\begin{lstlisting}[style=cli,basicstyle=\small\ttfamily,frame=single,numbers=none]
$ decdnnf_rs compute-model -i phi.nnf -a "1 -3"
s SATISFIABLE
v 1 -2 -3 4 0
$ decdnnf_rs compute-model -i phi.nnf -a "1 2"
s UNSATISFIABLE
\end{lstlisting}
\end{minipage}

\subparagraph*{Model Enumeration.} 

The enumeration problem, often referred to as \emph{AllSAT}, consists of generating the set of all satisfying assignments of a formula, $\mathcal{M}(\Phi[E])$, without redundancy. 
Models are typically produced in one of two forms: \emph{complete} or \emph{partial}. 
A \emph{complete model} is a total assignment specifying a truth value for every variable in $\mathit{Var}(\Phi)$. 
Given the combinatorial explosion of complete models in practical instances, \emph{partial models} (or \emph{cubes}) are frequently preferred as a more compact representation. 
A partial assignment constitutes a valid model if every total assignment extending it is also a satisfying assignment for the formula. 
Mathematically, a partial model $\omega$ defined over a subset of variables $X \subseteq \mathit{Var}(\Phi)$ intrinsically represents $2^{|\mathit{Var}(\Phi)| - |X|}$ distinct complete models. 
Enumerating these partial models is particularly efficient on \dDNNF{} representations, as the task naturally maps to extracting a set of disjoint paths from the root to the consistent leaves. 
\decdnnfrs{} relies on the \emph{model graphs} of~\cite{DBLP:conf/kr/LagniezL24}, which, combined with dynamic smoothness, yield disjoint partial models directly from the circuit, without redundancy.
Concretely, the free variables $F(e)$ of the traversed edges are either left unassigned, yielding partial models, or explicitly enumerated, yielding complete models.
Section~\ref{sec:parallel} shows how this enumeration is distributed among several threads.

\begin{example}[Ex.~\ref{ex:dDNNF} cont.]
The formula $\Phi$ has six complete models: \allowbreak{} 
$\{a,\neg b,c,d\}$, \allowbreak{} $\{\neg a, b,c,d\}$, \allowbreak{} $\{a,\neg b,c, \neg d\}$, \allowbreak{}
$\{\neg a, b,c, \neg d\}$, \allowbreak{} $\{a,\neg b,\neg c,d\}$, \allowbreak{} and $\{\neg a, b, \neg c,d\}$.
They are represented more compactly by four partial models: 
$\{a,\neg b,c\}$, $\{\neg a, b,c\}$, $\{a,\neg b,\neg c,d\}$, and $\{\neg a, b, \neg c,d\}$. 
The first one, $\{a,\neg b,c\}$, covers two complete models, since $d$ is left unassigned.
\end{example}

The \cmdname{model-enumeration} command prints the complete models, or the partial ones, with a \texttt{*} for each unassigned variable, when the \cliopt{c} (\clioptl{compact-free-vars}) flag is set:

\noindent\begin{minipage}{\linewidth}
\begin{lstlisting}[style=cli,basicstyle=\small\ttfamily,frame=single,numbers=none]
$ decdnnf_rs model-enumeration -i phi.nnf
v -1  2  3 -4 0
v -1  2  3  4 0
v -1  2 -3  4 0
v  1 -2  3 -4 0
v  1 -2  3  4 0
v  1 -2 -3  4 0
$ decdnnf_rs model-enumeration -i phi.nnf -c
v -1  2  3 *4 0
v -1  2 -3  4 0
v  1 -2  3 *4 0
v  1 -2 -3  4 0
\end{lstlisting}
\end{minipage}

\subparagraph*{Model Counting.} 

The \emph{Model Counting} ($\#\mathsf{SAT}$) task involves determining the exact number of satisfying assignments, denoted $\norm{\Phi[E]}$, under a given context. 
While strictly $\#\mathsf{P}$-complete for general \cnf{} formulas, this counting reduces to a linear-time algebraic evaluation on a \dDNNF{}. 
The computation is performed via a single bottom-up traversal that associates a count $c(N)$ with each node $N$.
Exploiting the decomposability property, the model count at any $\land$ gate is simply the product of the counts of its children.
Similarly, determinism allows an $\lor$ gate to sum the counts of its mutually exclusive children.
Free variables are handled on the fly, by injecting the necessary powers of $2$ when crossing the edges on which they are missing.
More precisely, for an edge $e$ to a child $M$, let $c(e) = 0$ if $L(e) \cap {\sim}E \neq \emptyset$ and $c(e) = c(M)$ otherwise; then $c(\top) = 1$, $c(\bot) = 0$, and
\[
    c(N) =
    \begin{cases}
        \prod_{e \text{ out of } N} c(e) & \text{if $N$ is an AND gate,}\\[1ex]
        \sum_{e \text{ out of } N} 2^{|F(e) \setminus \mathit{Var}(E)|} \cdot c(e) & \text{if $N$ is an OR gate,}
    \end{cases}
\]
the model count of the conditioned formula being $\norm{\Phi[E]} = 2^{|F_{\mathit{root}} \setminus \mathit{Var}(E)|} \cdot c(\mathit{root})$.
This ensures the exact count is computed without requiring prior structural smoothing of the circuit.
Since model counts routinely exceed the capacity of machine integers, they are computed with arbitrary-precision integers.
Finally, ignoring the free variables (i.e., replacing every factor $2^{|F(e) \setminus \mathit{Var}(E)|}$ by $1$) yields the number of partial models produced by the enumeration procedure; this variant is used to index partial models in Section~\ref{sec:parallel}.

\begin{example}[Ex.~\ref{ex:dDNNF} cont.]
As illustrated in Figure~\ref{fig:dDNNF}, the unconditioned model count for the root is $\norm{\Phi} = 6$ (indicated by the blue integers). 
When conditioned on the evidence $E = \{a\}$, the weight of the literal $\neg a$ drops to $0$. 
This zero propagates upward, effectively nullifying the $\neg a \land b$ branch. 
The root's total sum is consequently reduced, yielding a conditioned model count of $\norm{\Phi[E]} = 3$ (indicated by the red integers).
\end{example}

These two counts are computed by the \cmdname{model-counting} command:

\noindent\begin{minipage}{\linewidth}
\begin{lstlisting}[style=cli,basicstyle=\small\ttfamily,frame=single,numbers=none]
$ decdnnf_rs model-counting -i phi.nnf
6
$ decdnnf_rs model-counting -i phi.nnf -a "1"
3
\end{lstlisting}
\end{minipage}

\subparagraph*{Direct Access.} 

The \emph{direct access} query, denoted $\mathit{Access}(\Phi[E], k)$, retrieves the $k$-th model ($1 \leq k \leq \norm{\Phi[E]}$) of $\mathcal{M}(\Phi[E])$ according to a fixed total order on the models; if $k > \norm{\Phi[E]}$, the requested index exceeds the available models and an error is returned.
\decdnnfrs{} provides two direct access engines, which differ by the order they consider.

The first engine uses the lexicographic order $\prec_{lex}^{\tau}$ induced by a designated sequence of variables $\tau$, in which negative literals precede positive ones.
Since \dDNNF{} supports conditioning and model counting in polynomial time, the $k$-th model is retrieved by a sequence of counting queries.
The algorithm initializes an empty partial assignment $\sigma = \emptyset$ and an offset $o = 0$, the number of models preceding those that extend $\sigma$.
For each variable $x$ in the order of $\tau$, it then computes the model count of the negative branch, $c_{\neg x} = \norm{\Phi[E \cup \sigma \cup \{\neg x\}]}$.
If $o + c_{\neg x} \geq k$, the target model resides in the negative branch, and $\sigma$ is updated to $\sigma \cup \{\neg x\}$.
Otherwise, the target model lies in the positive branch, so $\sigma$ is updated to $\sigma \cup \{x\}$ and the offset to $o + c_{\neg x}$, since all the models of the negative branch precede it.
This deterministic descent retrieves the $k$-th model using $|\mathcal{P}|$ counting queries, i.e., in time $O(|\mathcal{P}| \cdot |\Phi|)$.
Its main advantage is that the order only depends on $\tau$: two logically equivalent circuits, possibly produced by different compilers, return the same $k$-th model.

The second engine uses an order induced by the structure of the circuit, and retrieves the $k$-th model through a single top-down traversal, once each node $N$ has been annotated with its conditioned count $c(N)$ (as depicted in Figure~\ref{fig:dDNNF}).
Assuming, without loss of generality, that all internal gates are binary, the algorithm traverses the circuit starting from the root with the target index $k$.
At each decomposable $\land$ gate $N = N_{\ell} \land N_r$, the target $k$ is split to recursively call $N_{\ell}$ with $1 + \lfloor (k-1) / c(N_r) \rfloor$ and $N_r$ with $1 + ((k-1) \bmod c(N_r))$.
At each deterministic $\lor$ gate $N = N_{\ell} \lor N_r$, the algorithm routes the search: if $k \le c(N_{\ell})$, it recursively calls $N_{\ell}$ with $k$; otherwise, it calls $N_r$ with $k - c(N_{\ell})$, where $c(N_{\ell})$ and $c(N_r)$ include the factors due to the free variables of the corresponding edges.
To handle dynamic smoothness, an edge $e$ to a node $M$ with a nonempty set of free variables $V = F(e) \setminus \mathit{Var}(E)$ is treated conceptually as an $\land$ gate $M \land (\top, V)$, where $(\top, V)$ stands for the $2^{|V|}$ assignments of $V$.
To retrieve the $k$-th assignment of $(\top, V)$, the algorithm uses a predefined variable ordering $(x_1, \dots, x_{|V|})$ and represents $k-1$ as a bit-vector: the literal is set to $\neg x_i$ if the $i$-th bit is $0$, and $x_i$ otherwise.
Finally, the literals labeling the traversed edges are added to the computed model.
This engine is faster than the lexicographic one, since it requires a single counting pass, which can be shared among all the queries made under the same evidence, followed by a traversal of at most linear size for each retrieved model.
However, the order it induces depends on the circuit: since different compilers, or different heuristics of the same compiler, produce different circuits for the same formula, the same index may yield different models on logically equivalent circuits.

\begin{example}[Ex.~\ref{ex:running} cont.]
With $\tau = (a,b,c,d)$, the six models of $\Psi$ are ordered as $0101 \prec 0110 \prec 0111 \prec 1001 \prec 1010 \prec 1011$, where each word gives the values of $a$, $b$, $c$, and $d$; the first model is thus $\{\neg a, b, \neg c, d\}$ and the third is $\{\neg a, b, c, d\}$.
Let us detail the retrieval of the fourth model.
Since $c_{\neg a} = 3 < 4$, the algorithm selects $a$ and sets $o = 3$; then $c_{\neg b} = 3$ and $o + c_{\neg b} \geq 4$, so it selects $\neg b$; similarly, $c_{\neg c} = 1$ and $o + c_{\neg c} \geq 4$, so it selects $\neg c$; finally, $c_{\neg d} = 0$ and $o + c_{\neg d} < 4$, so it selects $d$, which yields the model $\{a, \neg b, \neg c, d\}$.
\end{example}

The \cmdname{direct-access} command uses the structural engine by default, and the lexicographic one, with $\tau$ the order of the variable indices, when the \clioptl{lexicographic-order} flag is set.
Its \cliopt{n} option gives the index of the model, starting from $0$, so that the fourth model of the previous example is retrieved with \texttt{-n 3}:

\noindent\begin{minipage}{\linewidth}
\begin{lstlisting}[style=cli,basicstyle=\small\ttfamily,frame=single,numbers=none]
$ decdnnf_rs direct-access -i phi.nnf --lexicographic-order -n 3
v  1 -2 -3  4 0
$ decdnnf_rs direct-access -i phi.nnf -n 3
v  1 -2  3 -4 0
\end{lstlisting}
\end{minipage}

\subparagraph*{Uniform Sampling.} 

A uniform sampler $\mathcal{G}$ returns each model of $\mathcal{M}(\Phi[E])$ with the same probability $1/\norm{\Phi[E]}$.
\decdnnfrs{} reduces this query to direct access: it draws an integer $k$ uniformly at random in $\{1, \dots, \norm{\Phi[E]}\}$ and returns $\mathit{Access}(\Phi[E], k)$.
Both direct access engines can be used, and the choice between them is a trade-off between reproducibility and efficiency.
With the lexicographic engine, the sampled models only depend on the random seed and on $\tau$, which ensures strict, seed-based reproducibility regardless of the underlying circuit structure~\cite{DBLP:conf/jelia/LagniezL25}.
With the structural engine, which corresponds to the top-down sampling procedure of~\cite{SharmaGRM18}, sampling is faster, but applying the same random seed to logically equivalent but structurally different circuits yields different models.

\begin{example}[Ex.~\ref{ex:running} cont.]
To sample two models uniformly, we first draw two random integers between $1$ and $6$, e.g., $\{2, 4\}$. 
Using the lexicographic engine with $\tau = (a,b,c,d)$, we deterministically retrieve the models $\{\neg a, b, c, \neg d\}$ and $\{a, \neg b, \neg c, d\}$. 
Using the structural top-down traversal on the specific \dDNNF{} topology from Figure~\ref{fig:dDNNF}, retrieving the $2$-nd and $4$-th indices yields the models $\{\neg a, b, c, d\}$ and $\{a, \neg b, c, \neg d\}$.
\end{example}

The \cmdname{sampling} command draws the number of models given by its \cliopt{l} (\clioptl{limit}) option, with the structural engine by default or the lexicographic one with \clioptl{lexicographic-order}; the \cliopt{s} (\clioptl{seed}) option sets the random seed, which makes the samples reproducible:

\noindent\begin{minipage}{\linewidth}
\begin{lstlisting}[style=cli,basicstyle=\small\ttfamily,frame=single,numbers=none]
$ decdnnf_rs sampling -i phi.nnf -l 3 -s 42
v -1  2  3  4 0
v  1 -2 -3  4 0
v  1 -2  3 -4 0
$ decdnnf_rs sampling -i phi.nnf -l 3 -s 42 -a "1"
v  1 -2  3  4 0
v  1 -2 -3  4 0
v  1 -2  3 -4 0
\end{lstlisting}
\end{minipage}

\medskip

The next two sections extend these queries: Section~\ref{sec:parallel} parallelizes model enumeration by means of direct access, and Section~\ref{sec:semiring} generalizes model counting to commutative semirings.


\section{Parallel Model Enumeration~\label{sec:parallel}}
The enumeration procedure of Section~\ref{sec:queries} is inherently sequential: each model is computed from the previous one, by updating the edges selected at the OR gates of the model graph.
However, the models are produced in the order induced by the structural direct access engine of Section~\ref{sec:queries}.
Since the $k$-th model is retrieved in linear time, the enumeration can be started from any index, so that the set of indices $\{1, \ldots, \norm{\Phi[E]}\}$ can be split into ranges that are enumerated independently.
\decdnnfrs{} exploits this property to distribute the enumeration among threads, which only interact to share out the ranges.

\subparagraph*{Batches of indices.}
The indices are split into \emph{batches} of $b$ consecutive indices, $b$ being a parameter of the algorithm.
The only shared data is the lower bound of the next batch to be processed, protected by a mutex.
When a thread needs some work, it locks this bound, claims the batch $\{k, \ldots, \min(k + b - 1, \norm{\Phi[E]})\}$ starting at its current value $k$, moves it to $k + b$, and releases the lock.
The batches are thus distributed dynamically: a thread that processes a batch faster than the others, e.g., because its models are shorter to output, simply claims more batches, so that the load is balanced without any assumption on the cost of the models.
The enumeration ends when the bound reaches the number of models.

\subparagraph*{Processing a batch.}
To process the batch starting at index $k$, the thread calls the structural direct access engine on $k$.
Besides the $k$-th model, this engine returns the edge selected at each OR gate along its traversal; with the values given by the model to the free variables of these edges, this is the state that the enumeration procedure would reach after producing its first $k$ models.
The enumeration procedure starts from this state and computes the $b - 1$ following models sequentially.
Retrieving the first model of a batch costs a linear top-down traversal, amortized over the $b$ models of the batch.
The lexicographic engine cannot be used here, since its order differs from the order of enumeration.

Each thread owns its model counter, its direct access engine, and its enumeration state, so that the threads only synchronize to claim a batch.
The counting pass of the direct access engine is performed under the evidence $E$ of the enumeration, so that the parallel enumeration supports evidence like the sequential one.
When partial models are requested, the counter ignores the free variables (Section~\ref{sec:queries}), so that the indices refer to partial models.

\subparagraph*{Choosing the batch size.}
The batch size $b$ is a trade-off.
Small batches lead to frequent synchronizations and to a direct access query every $b$ models; large batches may leave threads idle at the end of the enumeration, when fewer batches remain than threads.
\decdnnfrs{} uses $b = 2^{16}$ by default, which makes the overhead negligible while leaving enough batches for the load to be balanced on large model sets; the library allows it to be changed.

\begin{example}[Ex.~\ref{ex:dDNNF} cont.]
Let us enumerate the six complete models of $\Phi$ with two threads $T_1$, $T_2$ and $b = 2$.
$T_1$ claims the batch $\{1, 2\}$ and $T_2$ the batch $\{3, 4\}$, so that the shared bound is set to $5$.
$T_1$ starts from the first model, while $T_2$ retrieves the third one by direct access; each thread then computes the next model of its batch by one enumeration step.
The first thread to finish claims the last batch $\{5, 6\}$, and both threads stop.
With partial models, the indices range over the four partial models of $\Phi$, and each thread processes one batch.
\end{example}

\subparagraph*{Interface.}
The models are given to a callback function which returns a Boolean indicating whether the enumeration should continue; when it returns \texttt{false}, the corresponding thread stops immediately.
A variant of this function provides each thread with a mutable data structure initialized by the user, e.g., an output buffer or a counter, which can be accessed after the enumeration.
Since the threads are independent, stopping all of them requires sharing a flag between the callbacks.
In Figure~\ref{fig:rust-parallel}, four threads check whether all the partial models contain a positive literal, and stop as soon as a model violates this property.
The models are not produced in the order of the sequential enumeration, since the batches are processed concurrently; each batch, however, is produced in order.

\begin{figure}[h]
\begin{lstlisting}[style=rust,basicstyle=\footnotesize\ttfamily,frame=single,numbers=none]
use std::{fs::File, rc::Rc, sync::atomic::{AtomicBool, Ordering}};
use decdnnf_rs::{D4Reader, DecisionDNNFReader, ParallelModelEnumerator};

fn main() {
    let (path, n_vars, assumptions) = read_cli(); // not described here
    // Loading the d-DNNF
    
    let mut ddnnf = D4Reader::default().read(File::open(path).unwrap()).unwrap();
    ddnnf.update_n_vars(n_vars);

    // Check each partial model has at least a positive literal using 4 threads.
    // Enumeration continues until the property is violated.
    let violated = AtomicBool::new(false);
    let mut par_enumerator = ParallelModelEnumerator::new(&ddnnf, true, 4);
    if let Some(ref a) = assumptions {
        par_enumerator.set_assumptions(Rc::clone(a));
    }
    par_enumerator.enumerate(|m| {
        if !m.iter().any(|l| l.is_some_and(|b| b.polarity())) {
            violated.store(true, Ordering::SeqCst);
        }
        !violated.load(Ordering::SeqCst)
    });
    println!("all models contain a positive literal: {}", !violated.into_inner());
}
\end{lstlisting}
\caption{Parallel enumeration of partial models using the Rust library.\label{fig:rust-parallel}}
\end{figure}

The parallel enumeration is available through the \cmdname{model-enumeration} command, with its \cmdname{{-}{-}threads} option.
In this case, each thread writes its models into its own output buffer, which is flushed to the standard output when it is full; the lines written by the different threads are thus never interleaved, but the order of the models is not preserved.
As noted in Section~\ref{sec:decdnnfrs}, the speedup of the command-line application is limited by the cost of writing the models, shared by all the threads, so that the parallel algorithm is best exploited through the library, where the callback typically consumes the models without printing them.

\section{Semiring Evaluation and Weighted Model Counting~\label{sec:semiring}}
The counting procedure of Section~\ref{sec:queries} only relies on the algebraic structure of the natural numbers through a handful of operations: the counts of the children of an OR gate are added, those of the children of an AND gate are multiplied, a falsified edge contributes $0$, the constant $\top$ contributes $1$, and the count of the child of an OR edge $e$ is multiplied by $2^{|F(e)|}$, one factor $2$ for each free variable of $e$ (Equation~\eqref{eq:freeVars}).
\decdnnfrs{} abstracts these operations away, so that the same traversal evaluates the circuit over any commutative semiring $\mathcal{S} = (S, \oplus, \otimes, e^{\oplus}, e^{\otimes})$ and any weight function $w$, thereby computing the algebraic model count of Section~\ref{sec:prelim}.
The only nontrivial point is to keep the two mechanisms that make the counting procedure efficient, namely implicit conditioning and dynamic smoothness, which do not rely on the semiring being the one of natural numbers.

\subparagraph*{Evaluation on edge-labeled circuits.}
Let $E$ be a consistent set of evidence literals.
For each variable $x$, let $w_E(x) = w(\ell)$ if $E$ contains a literal $\ell$ with $\mathit{Var}(\ell) = x$, and $w_E(x) = w(x) \oplus w(\neg x)$ otherwise.
In the edge-labeled representation of Section~\ref{sec:prelim}, the value $v_E(N)$ of a node $N$ is computed bottom-up as follows:
$v_E(\top) = e^{\otimes}$ and $v_E(\bot) = e^{\oplus}$;
for an AND gate (resp. an OR gate) $N$, $v_E(N)$ is the $\otimes$-product (resp. the $\oplus$-sum) of the values $v_E(e)$ of its outgoing edges, where an edge $e$ from $N$ to a child $M$ has the value
\[
    v_E(e) =
    \begin{cases}
        e^{\oplus} & \text{if } L(e) \cap {\sim}E \neq \emptyset, \\[2pt]
        \displaystyle \bigotimes_{\ell \in L(e)} w(\ell) \;\otimes\; v_E(M) \;\otimes \bigotimes_{x \in F(e)} w_E(x) & \text{otherwise,}
    \end{cases}
\]
with $F(e) = \emptyset$ for the edges leaving AND gates.
The result is $v_E(\Phi) = v_E(r) \otimes \bigotimes_{x \in F_{\mathit{root}}} w_E(x)$, where $r$ is the root of $\Phi$.

The three cases of $v_E(e)$ mirror the counting procedure.
An edge falsified by the evidence contributes the neutral element of $\oplus$, which, being absorbing for $\otimes$, cancels every product it takes part in: this is implicit conditioning.
The term $w_E(x)$ is the value of the tautology $x \lor \neg x$ that the smoothing transformation would conjoin to $e$ for the free variable $x$; when $x$ is fixed by the evidence, only the literal of $E$ remains, so that $w_E(x) = w(\ell)$.
The evaluation thus coincides with the bottom-up evaluation of the smooth circuit conditioned on $E$, and, by determinism and decomposability, $v_E(\Phi)$ is the algebraic model count of $\Phi$ restricted to the total assignments that extend $E$:
$    v_E(\Phi) = \bigoplus_{\omega \in \mathcal{M}(\Phi[E])} \; \bigotimes_{\ell \in \omega} w(\ell).
$

With the counting semiring and $w$ constant to $1$, we have $w_E(x) = 2$ when $x \notin \mathit{Var}(E)$ and $w_E(x) = 1$ otherwise, which gives back the factor $2^{|F(e) \setminus \mathit{Var}(E)|}$ of Section~\ref{sec:queries}.
In contrast with the approach of~\cite{DBLP:journals/japll/KimmigBR17}, the circuit does not need to be smoothed, and the weight function does not need to be neutral.
As for model counting, the evaluation is performed in a single traversal, and the time it takes is linear in the size of the circuit, up to the cost of the semiring operations.
The values $v_E(N)$ of all the nodes are stored, so that they can be reused by other queries, as the counts are reused by the structural direct access engine.

\begin{example}[Ex.~\ref{ex:d4format} cont.]\label{ex:semiring}
Consider the circuit $\Phi$ of Figure~\ref{fig:d4format} with the probability semiring and the weights $w(a) = 0.3$, $w(b) = 0.6$, $w(c) = 0.5$, $w(d) = 0.2$, and $w(\neg x) = 1 - w(x)$.
Without evidence, node~$2$ evaluates to $0.7 \times 0.6 + 0.3 \times 0.4 = 0.54$.
For node~$3$, the edge labeled with $c$ has the free variable $d$, hence the value $0.5 \times (0.2 + 0.8) = 0.5$, while the other edge has the value $0.5 \times 0.2 = 0.1$.
The root thus evaluates to $0.54 \times 0.6 = 0.324$, the probability of $\Phi$.
Under the evidence $E = \{a, d\}$, the edge of node~$2$ labeled with $\neg a$ is falsified and contributes $0$, so that node~$2$ evaluates to $0.3 \times 0.4 = 0.12$; the free variable $d$ of the edge labeled with $c$ is now fixed, so that this edge has the value $0.5 \times 0.2 = 0.1$ and node~$3$ evaluates to $0.2$.
The root evaluates to $0.024$, the probability of $\Phi \land a \land d$, which, divided by $w(a) \times w(d) = 0.06$, gives the conditional probability $0.4$ of $\Phi$ given $E$.
\end{example}

\subparagraph*{Implementation.}
The model counter of \decdnnfrs{} is generic in the type of the values it computes, and a semiring is defined as a pair of commutative monoids, one for $\oplus$ and one for $\otimes$, each made of a binary operation and its neutral element.
Four monoids are predefined: addition, multiplication, minimum, and maximum, with neutral elements $0$, $1$, $+\infty$, and~$-\infty$.
Two types of values are provided: arbitrary-precision integers, extended with $-\infty$ and $+\infty$, and floating-point numbers with the precision of the IEEE~754 double format, both relying on the GMP and MPFR libraries through the \texttt{rug} crate.
These building blocks give rise to the counting and probability semirings of Table~\ref{tab:semirings} with $(+, \times)$, to the min-plus and max-plus semirings, which compute the cost of a cheapest and of a most expensive model, with $(\min, +)$ and $(\max, +)$, to the max-times semiring with $(\max, \times)$, and to the bottleneck semirings $(\max, \min)$ and $(\min, \max)$, which compute, e.g., the best over all models of the weight of their worst literal.
For the max-times semiring, the neutral element of $\oplus$ is $-\infty$ instead of $0$: on non-negative weights, the two choices give the same value for a satisfiable formula, while an unsatisfiable one evaluates to $-\infty$.
The other combinations, such as $(+, +)$ or $(\max, \max)$, do not form a semiring, since $\otimes$ does not distribute over $\oplus$ or $e^{\oplus}$ is not absorbing for $\otimes$.
The method \texttt{check\_semiring} tests the axioms on a few values, and rejects these two combinations; this test is only partial, since a structure that passes it is not proved to be a semiring.
The command-line application runs it before the evaluation, whereas the library leaves this choice to the user.

The weights are given as a partial map from literals to values, the default weight being~$e^{\otimes}$.
In particular, the counting semiring without weights, which is the default, computes the model count.
The semiring cannot be changed when counting partial models (Section~\ref{sec:queries}), since their number is not an algebraic model count.

\subparagraph*{Interface.}
In the library, the semiring and the weights are given to the model counter, whose other methods are unchanged, so that the evidence can be changed between two evaluations as for model counting.
In the command-line application, the semiring is given to the \cmdname{model-counting} command by the \cliopt{s} (\clioptl{semiring}) option, which takes the path to a JSON file.
This file gives the type of the values (\texttt{integer} or \texttt{float}), the monoids used for $\oplus$ and $\otimes$ (\texttt{sum}, \texttt{product}, \texttt{min}, or \texttt{max}), and optionally the weights of the literals, which are identified by their DIMACS indices.
When the option is not set, the command counts the models of the formula, as in the conference version.
The following listing evaluates the circuit $\Phi$ with the probability semiring and the weights of Example~\ref{ex:semiring}, without evidence and under the evidence $E = \{a, d\}$:

\noindent\begin{minipage}{\linewidth}
\begin{lstlisting}[style=cli,basicstyle=\small\ttfamily,frame=single,numbers=none]
$ cat proba.json
{ "number_type": "float",
  "sum_op": "sum",
  "product_op": "product",
  "weights": { "1": 0.3, "-1": 0.7, "2": 0.6, "-2": 0.4,
               "3": 0.5, "-3": 0.5, "4": 0.2, "-4": 0.8 }
}
$ decdnnf_rs model-counting -i phi.nnf -s proba.json
3.2400000000000001e-1
$ decdnnf_rs model-counting -i phi.nnf -s proba.json -a "1 4"
2.4000000000000000e-2
\end{lstlisting}
\end{minipage}

\subparagraph*{Adding a semiring.}
The predefined monoids are only a convenience: a monoid is made of an arbitrary binary function on the values, of its neutral element, and of a name used in the log messages, so that a new semiring can be defined outside of the library, without modifying the counter.
Let us illustrate this with the \emph{log semiring} $(\mathbb{R} \cup \{-\infty\}, \oplus_{\log}, +, -\infty, 0)$, where $a \oplus_{\log} b = \log(e^a + e^b)$, which is not provided by the tool and cannot be obtained by combining the predefined monoids.
The logarithm is an isomorphism from the probability semiring to this semiring: evaluating a circuit in the log semiring with the weights $\log \circ\, w$ gives the logarithm of its weighted model count under $w$, which is convenient when the weights are available as log-probabilities.

\begin{figure}[h!]
\begin{lstlisting}[style=rust,basicstyle=\footnotesize\ttfamily,frame=single,numbers=none]
use std::{fs::File, rc::Rc};
use decdnnf_rs::{
    semiring::{self, SemiringItemType, FLOAT_PRECISION},
    Assumptions, D4Reader, DecisionDNNFReader, Literal, ModelCounter, Monoid, Semiring,
};
use rug::Float;

// log(e^a + e^b), computed without leaving the log space
fn log_add(a: &Float, b: &Float) -> Float {
    let (hi, lo) = if a > b { (a, b) } else { (b, a) };
    if lo.is_infinite() {
        return hi.clone(); // lo is the neutral element
    }
    let gap = Float::with_val(FLOAT_PRECISION, lo - hi);
    hi + gap.exp().ln_1p()
}

fn log_semiring() -> Semiring<Float> {
    let log_sum = Monoid::new(Box::new(log_add), Float::minus_infinity(), "log-sum");
    Semiring::new(log_sum, semiring::sum_monoid())
}

fn main() {
    let ddnnf = D4Reader::default().read(File::open("phi.nnf").unwrap()).unwrap();
    // The logarithms of the weights of the example, indexed by literal
    let mut weights = vec![None; ddnnf.n_vars() * 2];
    for (var, p) in [(1, 0.3), (2, 0.6), (3, 0.5), (4, 0.2)] {
        let log = |x: f64| Some(Float::with_val(FLOAT_PRECISION, x).ln());
        weights[Literal::from(var).into_usize()] = log(p);
        weights[Literal::from(-var).into_usize()] = log(1.0 - p);
    }
    let mut counter = ModelCounter::<Float>::new(&ddnnf, false);
    counter.set_semiring(log_semiring()).unwrap();
    counter.set_weights(weights).unwrap();
    println!("{}", counter.global_count()); // -1.1270117631898076

    // Under the evidence {a, d}
    let evidence = vec![Literal::from(1), Literal::from(4)];
    counter.set_assumptions(Rc::new(Assumptions::new(ddnnf.n_vars(), evidence)));
    println!("{}", counter.global_count()); // -3.7297014486341911
}
\end{lstlisting}
\caption{Defining the log semiring and evaluating the circuit $\Phi$ of Example~\ref{ex:semiring} over it with the Rust library.\label{fig:rust-semiring}}
\end{figure}

Figure~\ref{fig:rust-semiring} gives the complete implementation, which fits in two functions.
The function \texttt{log\_add} implements $\oplus_{\log}$, relying on the fact that $a \oplus_{\log} b = a + \log(1 + e^{b - a})$ when $a \geq b$; the neutral element is handled separately, since $b - a$ is undefined when $a = b = -\infty$.
The function \texttt{log\_semiring} builds the semiring from the resulting monoid and from the predefined addition, whose neutral element $0$ is the expected value of $e^{\otimes}$.
The rest of the program uses the model counter as usual, and neither implicit conditioning nor dynamic smoothness requires additional work.
On the circuit $\Phi$ with the weights of Example~\ref{ex:semiring}, the program prints $-1.127\ldots$ and $-3.729\ldots$, which are the logarithms of $0.324$ and of $0.024$.

\section{The \decdnnfrs{} reasoner~\label{sec:decdnnfrs}}

\begin{figure}[h!]
\centering
\begin{tikzpicture}[
    node distance=1.2cm and 1.5cm,
    data/.style={
        rectangle,
        draw,
        thick,
        fill=blue!5,
        text width=2.2cm,
        align=center,
        minimum height=1cm,
        font=\small\bfseries,
        rounded corners=2pt
    },
    process/.style={
        rectangle,
        draw,
        thick,
        fill=orange!10,
        text width=2.5cm,
        align=center,
        minimum height=1cm,
        font=\small
    },
    interface/.style={
        diamond,
        draw,
        thick,
        fill=green!5,
        text width=1.5cm,                
        align=center,
        inner sep=0pt,
        font=\footnotesize\ttfamily,
        aspect=1.5
    },
    arrow/.style={
        ->,
        >=Stealth,
        thick,
        shorten >=1pt
    }    
]

\node[data] (formula) {Propositional\\Formula (\cnf)};
\node[process, right=of formula] (compiler) {Knowledge\\Compiler\\(e.g., \texttt{d4})};

\node[data, below=1.8cm of compiler] (ddnnf_file) {\dDNNF{}\\Circuit File};

\node[thick,rounded corners=5pt,rectangle,fill=orange!5,draw,below=of ddnnf_file, text width=10cm, text height=2cm] (bigbox){};

\node[process, below=of bigbox] (engine) {\textbf{\decdnnfrs{}}\\Core Engine};

\node[interface, below=1.7cm of ddnnf_file,xshift=-4cm] (rust_lib) {Rust Lib};
\node[interface, right=of rust_lib,xshift=-1cm] (cli) {CLI};
\node[interface, right=of cli,xshift=-1cm] (python) {Python\\Bindings};
\node[interface, right=of python,xshift=-1cm] (c) {C\\Bindings};

\draw[arrow] (formula) -- (compiler);
\draw[arrow] (compiler) -- (ddnnf_file);
\draw[arrow] (ddnnf_file) -- (bigbox.north);

\draw[arrow] (bigbox.west) -- ++(-0.5cm,0) |- node[pos=0.75, above, font=\footnotesize, text width=2.5cm, align=center] {Query the\\core engine} (engine.west);

\draw[arrow] (engine.east) -| node[pos=0.25, above, font=\footnotesize, text width=3cm, align=center] {Retrieve answer\\from core engine} ([xshift=0.5cm]bigbox.east) -- (bigbox.east);

\coordinate (sep) at ($(compiler.south)!0.5!(ddnnf_file.north)$);
\draw[dashed, blue!50, thick] ($(sep -| bigbox.west) + (-0.8cm,0)$) -- ($(sep -| bigbox.east) + (0.8cm,0)$);
\node[font=\small\itshape, blue, anchor=south east] at ($(sep -| bigbox.east) + (0.8cm,0.1cm)$) {Offline Phase};
\node[font=\small\itshape, blue, anchor=north east] at ($(sep -| bigbox.east) + (0.8cm,-0.1cm)$) {Online Phase};

\end{tikzpicture}
\caption{The \decdnnfrs{} pipeline. A \cnf{} formula is compiled offline into a \dDNNF{}. The resulting circuit is loaded into the \decdnnfrs{} core, enabling efficient, repeated queries through four distinct interfaces.\label{fig:pipeline}}
\end{figure}
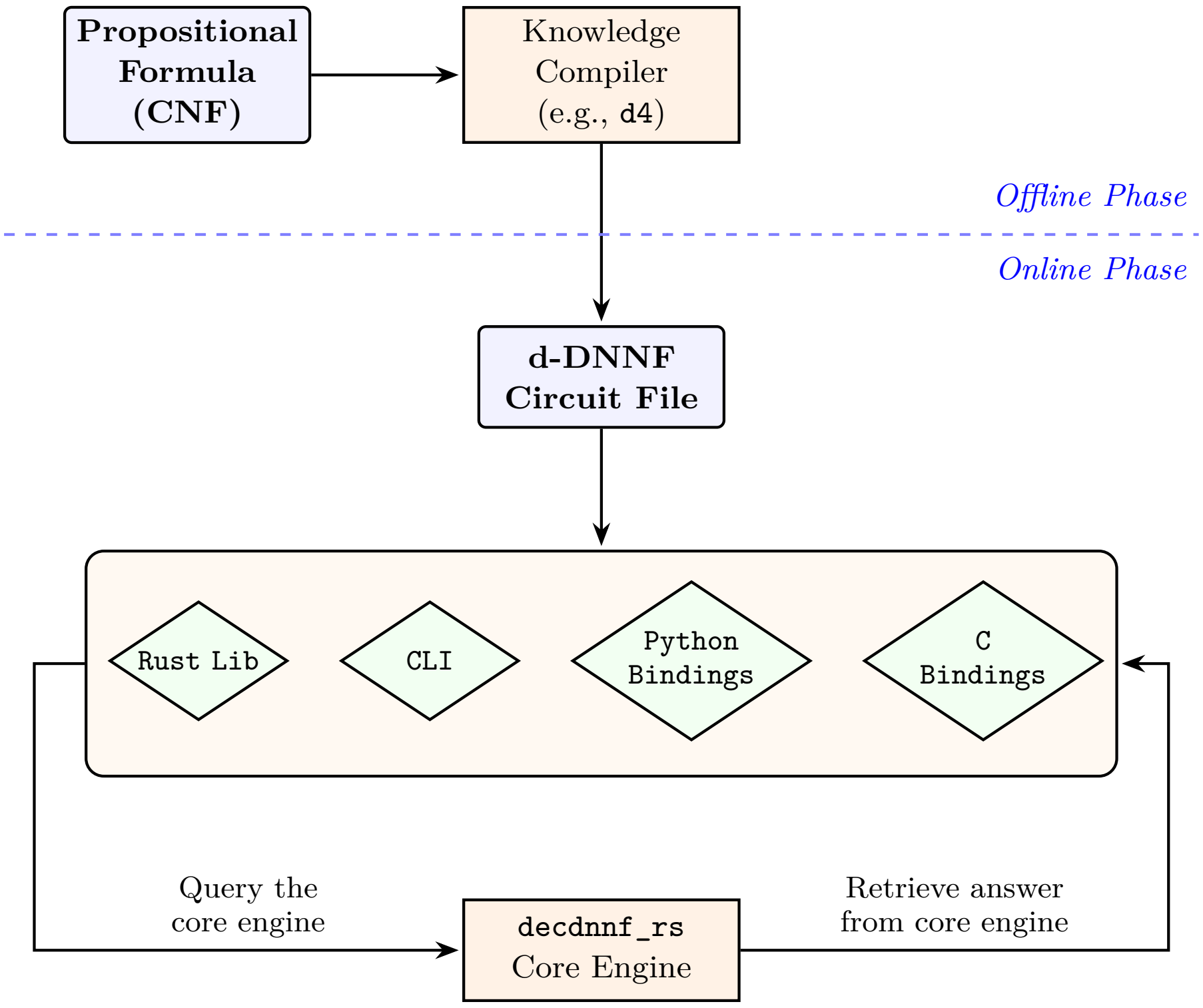

Figure~\ref{fig:pipeline} illustrates the overarching architecture and typical workflow of the \decdnnfrs{} framework, which is strictly divided into an offline compilation phase and an online querying phase. 
During the \emph{offline phase}, an initial propositional formula (typically in \cnf{}) is processed by an external, state-of-the-art knowledge compiler, such as \texttt{d4}, to generate an equivalent \dDNNF{} circuit file. 
This computationally intensive compilation step is performed only once.
The \emph{online phase} begins when this serialized \dDNNF{} file is passed to one of the framework's four distinct interfaces: 
a native \textbf{Rust library} for seamless embedding, 
a comprehensive \textbf{CLI (Command-Line Interface)} for standalone execution, 
or \textbf{Python} and \textbf{C bindings} for integration into data science pipelines and legacy codebases.
As depicted in the diagram, the user interacts exclusively with their chosen interface. 
The interface is responsible for submitting the loaded circuit, along with any specific queries and evidence, down to the underlying \decdnnfrs{} core engine. 
The core engine then executes the advanced reasoning tasks detailed in Section~\ref{sec:queries} and routes the computed answer back up to the interface. 
This decoupled architecture allows practitioners to repeatedly interact with the circuit to rapidly retrieve results without ever needing to recompile the original formula.

Regardless of the manipulation interface employed, the process always begins with loading a \dDNNF{} formula from a file.
During this loading phase, \decdnnfrs{} performs validation checks to ensure the formula's correctness.
Errors are raised if unreachable nodes are detected or if a node violates the decomposability property.
Furthermore, the library attempts to verify the determinism of disjunction nodes by searching for opposing literals within their children.
However, as the absence of such opposing literals is not a definitive indicator of determinism, warnings are issued in these instances rather than errors.
Since these checks can be computationally expensive, the possibility is let to the user to deactivate them.

As previously discussed, \decdnnfrs{} natively processes the standard textual output generated by the \dfour{} compiler. 
Because this format omits the total variable count, the engine infers it from the highest index present in the circuit.
However, if this inferred maximum index differs from the actual variable count, the user can manually specify the true number of variables through the interface to ensure accurate query evaluation.

When integrating the library or its bindings, a \dDNNF{} circuit is parsed only once, regardless of the number of subsequent queries. 
Conversely, to maintain a stateless and straightforward design, the CLI application does not support batching multiple queries within a single execution. 
As a result, the formula must be reloaded from disk for every individual query, which can introduce a substantial I/O bottleneck. 
To mitigate this overhead, the CLI includes a dedicated command that compiles the standard, text-based \dDNNF{} into a highly optimized binary format. 
Utilizing this binary representation drastically accelerates parsing, effectively minimizing the latency associated with repeated CLI invocations.

The CLI application is designed for accessibility and ease of use. 
It features a suite of commands that can be listed by invoking the root application with the \texttt{{-}{-}help} flag:

\noindent\begin{minipage}{\linewidth}
\begin{lstlisting}[style=cli,basicstyle=\footnotesize\ttfamily,frame=single,numbers=none,breaklines=true,breakindent=12em,postbreak={}]
$ decdnnf_rs --help
decdnnf_rs 2.0.0
Jean-Marie Lagniez <lagniez@cril.fr>:Emmanuel Lonca <lonca@cril.fr>
decdnnf-rs, a library for Decision-DNNFs.

USAGE:
    decdnnf_rs <SUBCOMMAND>

SUBCOMMANDS:
    compute-model        returns a model of the formula
    direct-access        returns the model at a given index in the ordered list of models of the formula
    help                 Prints this message or the help of the given subcommand(s)
    model-counting       counts the models of the formula
    model-enumeration    enumerates the models of the formula
    sampling             performs a uniform sampling among the models of the formula
    translation          translates a formula from an input format into an output format
\end{lstlisting}
\end{minipage}

Detailed configuration options and usage instructions for any specific command are accessible by appending the \texttt{{-}{-}help} flag to it, as shown below with an excerpt of the options of the \cmdname{model-counting} command (log messages omitted).
Several options are shared among the commands, such as the ones related to the input formula (\cliopt{i}, \clioptl{input-format}, \clioptl{n-vars}, and \clioptl{do-not-check}), to the evidence (\cliopt{a}), and to the logging level; their use is illustrated in Section~\ref{sec:queries}.

\noindent\begin{minipage}{\linewidth}
\begin{lstlisting}[style=cli,basicstyle=\footnotesize\ttfamily,frame=single,numbers=none,breaklines=true,breakindent=12em,postbreak={}]
$ decdnnf_rs model-counting --help
[...]
OPTIONS:
        --logging-level <APP_HELPER_LOGGING_LEVEL_ARG>
            set the minimal logging level [default: info]  [possible values: trace, debug, info, warn, error, off]
    -a, --assumptions <ARG_ASSUMPTIONS>
            sets some assumptions as a string of blank separated DIMACS literals
    -i, --input <ARG_INPUT>
            the input file that contains the Decision-DNNF formula
        --input-format <ARG_INPUT_FORMAT>
            the format of the input file (default is smart) [default: smart]  [possible values: bin, d4, smart]
        --n-vars <ARG_N_VARS>
            sets the number of variables (must be higher are equal to the highest variable index)
    -s, --semiring <ARG_SEMIRING>
            the input file that contains the semiring used to count
\end{lstlisting}
\end{minipage}

For repeated queries on a specific \dDNNF{} instance, directly integrating the \decdnnfrs{} library is highly recommended for optimal performance.
First, it allows the formula to be loaded and parsed only once. This one-time initialization also covers essential preprocessing steps, such as computations related to the dynamic tracking of the circuit's smoothness. 
Furthermore, the library minimizes I/O overhead by retaining query results in memory rather than serializing them to the standard output. 
This optimization is particularly critical when dealing with the massive result sets generated by sampling or enumeration tasks. 
For instance, the framework's parallel enumeration algorithm leverages direct access queries to allow multiple threads to compute batches of models concurrently. 
While this parallel speedup is largely bottlenecked by console I/O when using the CLI application, invoking the algorithm directly via the library unlocks its full performance potential.

Using the library typically involves loading the formula, creating the query object, setting the evidence, and then computing or iterating over the results, as illustrated by Figure~\ref{fig:rust-example}, which first counts the models and then enumerates them.
The same methods are used for complete and partial models, the only difference being the Boolean given when the query object is created.
To accommodate both cases, a model is represented as a vector of optional literals, in which the free variables of partial models are set to \texttt{None}.
The model counter is generic in the type of the values it computes (Section~\ref{sec:semiring}); counting models is done with the type \texttt{SemiringInteger} of arbitrary-precision integers.

\begin{figure}[tbp]
\begin{lstlisting}[style=rust,basicstyle=\footnotesize\ttfamily,frame=single,numbers=none]
use std::{fs::File, rc::Rc};
use decdnnf_rs::{
    D4Reader, DecisionDNNFReader, ModelCounter, ModelEnumerator, SemiringInteger,
};

fn main() {
    let (path, n_vars, assumptions) = read_cli(); // not described here
    // Loading the d-DNNF
    let mut ddnnf = D4Reader::default().read(File::open(path).unwrap()).unwrap();
    ddnnf.update_n_vars(n_vars);

    // Counting complete models, then under the evidence
    let mut counter = ModelCounter::<SemiringInteger>::new(&ddnnf, false);
    println!("formula has {} models", counter.global_count());
    if let Some(ref a) = assumptions {
        counter.set_assumptions(Rc::clone(a));
        println!("formula has {} models under assumptions", counter.global_count());
    }
    // Enumerating the complete models under the evidence
    let mut enumerator = ModelEnumerator::new(&ddnnf, false);
    if let Some(ref a) = assumptions {
        enumerator.set_assumptions(Rc::clone(a));
    }
    while let Some(m) = enumerator.compute_next_model() {
        println!("new model: {m:?}");
    }
}
\end{lstlisting}
\caption{Model counting and enumeration using the Rust library.\label{fig:rust-example}}
\end{figure}

The core Rust codebase, encompassing both the library and the CLI application, is open-source and hosted on \texttt{GitHub}~\cite{WEB:Github/decdnnfrs}, with published packages available via \texttt{crates.io}~\cite{WEB:Crates_io/decdnnfrs}.
Comparing to the versions of the tool used for~\cite{DBLP:conf/kr/LagniezL24} and \cite{DBLP:conf/jelia/LagniezL25}, we added the ability to condition the queries using assumption literals and we finalized the high-performance parallel enumeration engine.
Additionally, dedicated C and Python bindings are maintained in separate \texttt{GitHub} repositories~\cite{WEB:Github/decdnnfrs-c, WEB:Github/decdnnfrs-py}. 
Note that the C bindings require the GNU Multiple Precision Arithmetic Library (GMP) as a system dependency.
The C interface follows the same workflow as the library, except that, in the absence of objects, queries are configured by parameters, and different functions are used depending on whether evidence is given; as for the Python bindings, enumeration and sampling require a callback function, which is called for each model.
The Python bindings follow the object-oriented style of the library: loading a formula creates an object on which the queries are invoked.
Figures~\ref{fig:python-example} and~\ref{fig:c-example} give the counting and enumeration example of Figure~\ref{fig:rust-example} in Python and in C.

\begin{figure}[tbp]
\begin{lstlisting}[style=python,basicstyle=\footnotesize\ttfamily,frame=single,numbers=none]
import decdnnf_rs_py
import sys

def print_model(m):
    print("new model:", m)

def main(path, **kwargs):
    ddnnf = decdnnf_rs_py.PyDecisionDNNF(path)
    if "n-vars" in kwargs:
        ddnnf.update_n_vars(int(kwargs["n-vars"]))
    new_kwargs = {}
    if "compact" in kwargs:
        new_kwargs["compact"] = kwargs["compact"] not in ["false", "off", "0"]
    print("formula has", ddnnf.count_models(**new_kwargs), "models")
    if "assumptions" in kwargs:
        new_kwargs["assumptions"] = [int(x) for x in kwargs["assumptions"].split(',')]
        n = ddnnf.count_models(**new_kwargs)
        print("formula has", n, "models under assumptions")
    ddnnf.enumerate_models(print_model, **new_kwargs)

if __name__ == '__main__':
    main(sys.argv[1], **dict(arg.split('=') for arg in sys.argv[2:]))
\end{lstlisting}
\caption{Model counting and enumeration using the Python bindings; the keyword arguments are the number of variables (\texttt{n-vars}), the evidence (\texttt{assumptions}, a comma-separated list of literals), and whether partial models are considered (\texttt{compact}).\label{fig:python-example}}
\end{figure}

Comprehensive documentation and practical examples accompany the Rust library; notably, the CLI application's source code (located in the \texttt{src/app} directory) serves as a primary, real-world reference implementation. 
Finally, it is important to emphasize that parallel model enumeration is not supported within the Python bindings. Python's Global Interpreter Lock (GIL) fundamentally prevents true thread-based parallelism, which would negate the concurrency performance gains achieved by the underlying \decdnnfrs{} engine.

\begin{figure}[!tbp]
\begin{lstlisting}[style=c,basicstyle=\footnotesize\ttfamily,frame=single,numbers=none]
#include <stdio.h>
#include <stdlib.h>
#include "decdnnf.h"

void print_model(const CModel *model) {
    puts("v ");
    for(int i=0; i<model->len; ++i) {
        printf("%d ", model->ptr[i]);    
    }
    puts("0");
}

int main(int argc, char **argv) {
    char *path = argv[argc-1];
    long n_vars = read_n_vars(argc, argv); // not described here
    int* assumptions;
    int n_assumptions = read_assumptions(argc, argv, &assumptions); // not described

    CDecisionDNNF* ddnnf = ddnnf_new_d4(path);
    if(n_vars != -1) {
        ddnnf_update_n_vars(ddnnf, (uint64_t) n_vars);
    }
    
    mpz_t n_models;
    ddnnf_count_models(ddnnf, n_models);
    char* str_n_models = mpz_get_str (NULL, 10, n_models);
    printf("formula has %s models\n", str_n_models);
    free(str_n_models);
    mpz_clear(n_models);
    if(n_assumptions) {
        ddnnf_count_models_under_assumptions(ddnnf, n_models,
                                             n_assumptions, assumptions);
        char* str_n_models = mpz_get_str (NULL, 10, n_models);
        printf("formula has %s models under assumptions\n", str_n_models);
        free(str_n_models);
        mpz_clear(n_models);
    }

    CModelEnumerationOptions options = read_options(argc, argv); // not described here
    if(n_assumptions) {
        ddnnf_model_enumeration_under_assumptions(ddnnf, print_model,
                                                  n_assumptions, assumptions, options);
    } else {
        ddnnf_model_enumeration(ddnnf, print_model, options);
    }

    ddnnf_free(ddnnf);
    if(n_assumptions) {
        free(assumptions);    
    }
    return 0;
}
\end{lstlisting}
\caption{Model counting and enumeration using the C bindings.\label{fig:c-example}}
\end{figure}

All the source code of \decdnnfrs{}, namely the core library and CLI application together with the C and Python bindings, is released as free software on \texttt{GitHub}: the core codebase, which gathers the library and the CLI application, is in the \texttt{crillab/decdnnf\_rs} repository~\cite{WEB:Github/decdnnfrs}, while the C bindings and the Python bindings are maintained in the \texttt{crillab/decdnnf\_rs\_c}~\cite{WEB:Github/decdnnfrs-c} and \texttt{crillab/decdnnf\_rs\_py}~\cite{WEB:Github/decdnnfrs-py} repositories, respectively.
Rust developers can directly rely on the library, published as the \texttt{decdnnf\_rs} crate on \texttt{crates.io}~\cite{WEB:Crates_io/decdnnfrs} and usable through the usual \texttt{cargo} workflow, \emph{e.g.}, with \texttt{cargo add decdnnf\_rs}; since the crate also provides the CLI application, its binary can likewise be installed with \texttt{cargo install decdnnf\_rs}.
The Python bindings are additionally distributed as a \texttt{wheel} on the Python Package Index, under the name \texttt{decdnnf-rs-py}~\cite{WEB:Pypi/decdnnfrs-py}, and can be installed with \texttt{pip install decdnnf-rs-py}.
For the C bindings, which are not published on a package manager, the source must be fetched from the \texttt{crillab/decdnnf\_rs\_c} repository and compiled, requiring GMP as a system dependency as noted above.

\section{Experimental Evaluation~\label{sec:experiments}}
\subparagraph*{Experimental setup.}
Our benchmark suite gathers 3,828 CNF instances: 1,960 instances from enumeration studies~\cite{SpallittaSB24} ({\em binary:} 50 binary-clause, {\em rnd3sat:} 410 random 3-SAT, {\em CBS:} 1,000 random 3-SAT with controlled backbone size, and {\em BMS:} 500 backbone-minimal instances), 246 instances from three recent model counting competitions\footnote{\url{https://mccompetition.org}} ({\em competition}), 197 instances from the evaluation of \dfour{}~\cite{LagniezM17} ({\em compilation}), and 1,425 instances from uniform sampling studies~\cite{SharmaGRM18,DBLP:conf/jelia/LagniezL25} ({\em KUS}, named after the sampler of~\cite{SharmaGRM18}).
This is the same benchmark suite as in~\cite{DBLP:conf/ijcai/BiereLL26}, and our experiments are carried out on the 3,596 satisfiable \decDNNF{} circuits obtained by compiling these instances with \dfour{} under a one-hour timeout.
All the instances of the four enumeration families were compiled; the 232 discarded instances (53 from {\em competition}, 10 from {\em compilation}, and 169 from {\em KUS}) are either unsatisfiable or could not be compiled within one hour.
Table~\ref{tab:benchmarks} gives the number of circuits obtained for each family and the distribution of their sizes, as defined in Section~\ref{sec:queries}, i.e., counting the literals labeling the edges and the free variables of the edges in addition to the nodes and edges.
These literals and free variables account for 82\% of the size of a circuit in median: for instance, the {\em KUS} circuit \texttt{blockmap\_20\_02} has only 2,326 nodes and edges, but $6.1 \cdot 10^6$ literals on its edges and $7.4 \cdot 10^6$ free variables, for a size of $1.3 \cdot 10^7$.
The sizes range from 10 to more than $1.7 \cdot 10^9$, with a median of 9,057; 1,732 circuits have a size of at least $10^4$, and the 257 circuits of size at least $10^7$ all come from the {\em competition}, {\em compilation}, and {\em KUS} families.

\begin{table}[h]
\centering
\begin{tabular}{l r r r r r}
\toprule
 & & & \multicolumn{3}{c}{Circuit size} \\
\cmidrule(lr){4-6}
Family & CNF instances & Circuits & Min & Median & Max \\
\midrule
{\em binary} & 50 & 50 & 10 & 208 & 404 \\
{\em rnd3sat} & 410 & 410 & 96 & 8,990 & 849,785 \\
{\em CBS} & 1,000 & 1,000 & 1,819 & 8,211 & 112,107 \\
{\em BMS} & 500 & 500 & 333 & 1,955 & 4,023,090 \\
{\em competition} & 246 & 193 & 229 & 1,463,000 & 1,767,901,890 \\
{\em compilation} & 197 & 187 & 28 & 8,595 & 1,365,764,659 \\
{\em KUS} & 1,425 & 1,256 & 46 & 32,353 & 978,025,026 \\
\midrule
Total & 3,828 & 3,596 & 10 & 9,057 & 1,767,901,890 \\
\bottomrule
\end{tabular}
\caption{Number of CNF instances, number of \decDNNF{} circuits obtained with \dfour{}, and size of these circuits (Section~\ref{sec:queries}), per benchmark family.\label{tab:benchmarks}}
\end{table}

All experiments ran on machines equipped with AMD EPYC 9355 32-core processors and 1~TB of RAM, running Rocky Linux 9.5.
Each experiment requiring at most 8 cores was restricted to a single NUMA area of a processor (8 cores with their dedicated memory channels), and was limited to 64~GB of RAM.
For parallel enumeration tasks, the number of NUMA areas was increased accordingly but the memory was still limited to 64~GB.
The timeout was set to 20 minutes: CPU time for sequential computations, and wall-clock time for experiments related to parallel computations (even for the 1-core variant). 
The formula loading time is not taken into account.



\subparagraph*{Query generation.}
The queries are generated following the protocol of~\cite{DBLP:conf/kr/LagniezL26}, designed to mimic real-world usage patterns.
For each instance, a model $\omega$ of the CNF formula, called the \emph{seed model}, is first computed with the SAT solver \texttt{kissat}~\cite{WEB:Github/kissat}, and a batch of 100 queries is generated for each query type.
The number of evidence literals $|E|$ increases by one from a query to the next, from one literal up to $2\%$ of the variables of the formula, after which it starts again from one; each batch thus covers a range of conditionings, from lightly to moderately constrained subspaces.
For model counting, direct access, and uniform sampling, the evidence literals are taken from $\omega$ without modification, which guarantees that the conditioned formula has at least one model (the seed model) and prevents trivial answers.
For model search, the literals are also taken from $\omega$, but the polarity of each of them is flipped with probability $0.5$, which yields a mix of satisfiable and unsatisfiable queries.
Finally, the position of a query in its batch sets its parameter: the $i$-th direct access query asks for the $i$-th model, and the $i$-th uniform sampling query for $i$ samples.

\subparagraph*{Model counting and satisfiability.}
For every query type, the time reported for an instance is the total time of its 100 queries.
It excludes the reading of the circuit, but includes the one-time preprocessing shared by the queries, if any, such as the computation of the free variables of the edges (Section~\ref{sec:queries}).
The runs that reach the 20-minute timeout or the memory limit are drawn at the top of the plots, at the $10^4$-second mark.

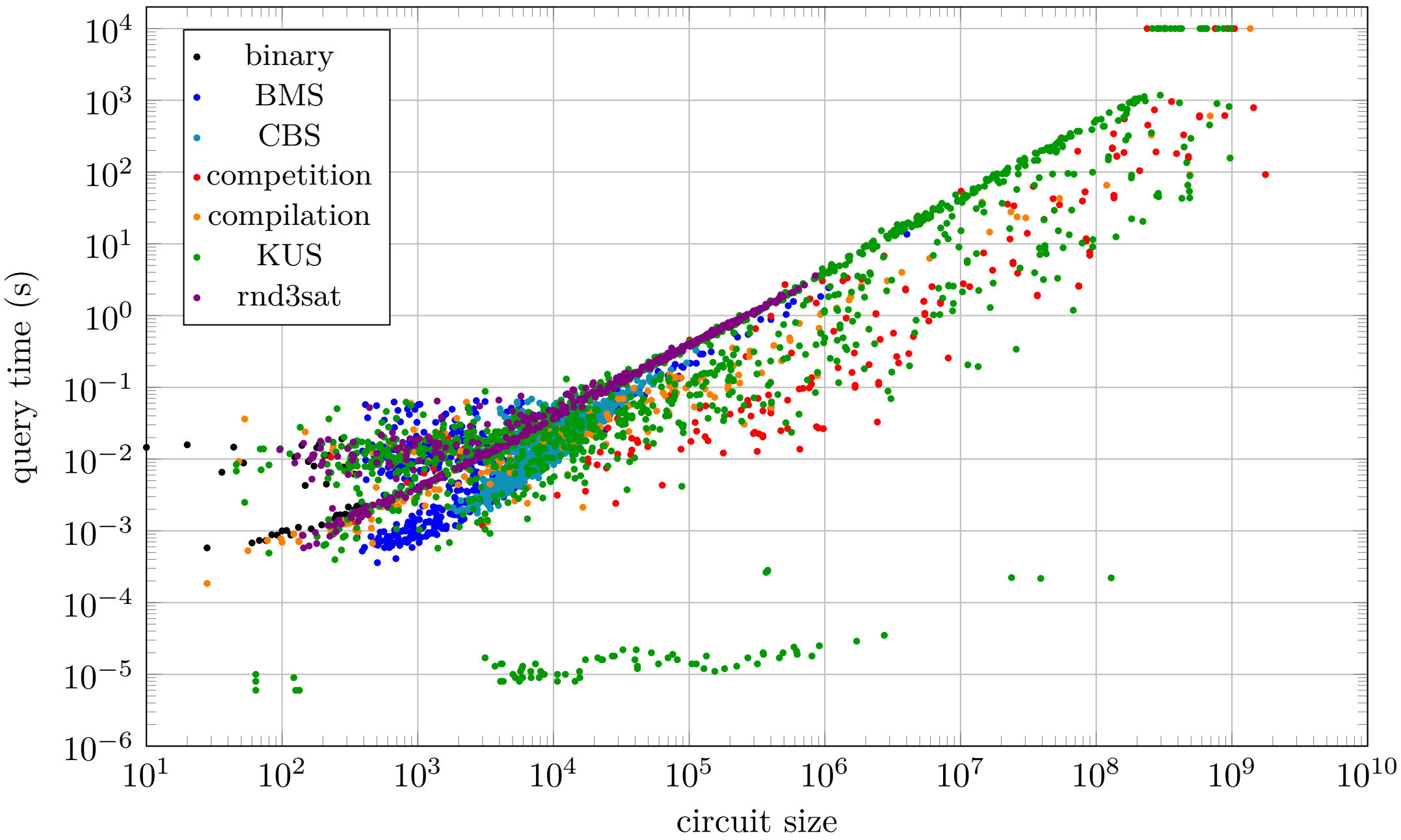
\begin{figure}[h]
\centering
\begin{tikzpicture}
\begin{axis}[
    width=1\linewidth,
    height=0.65\linewidth,
    xlabel={circuit size},
    ylabel={query time (s)},
    xmode=log, xmin=10, xmax=1e10,
    ymode=log, ymin=1e-6, ymax=20000,
    legend pos=north west,
    legend style={font=\small},
    grid=major,
    every axis plot/.append style={only marks, mark=*, mark size=0.8pt}
]
\addplot[black] table {results/queries-m-binary.dat};
\addlegendentry{binary}
\addplot[blue] table {results/queries-m-BMS.dat};
\addlegendentry{BMS}
\addplot[cyan!70!black] table {results/queries-m-CBS.dat};
\addlegendentry{CBS}
\addplot[red] table {results/queries-m-competition.dat};
\addlegendentry{competition}
\addplot[orange] table {results/queries-m-compilation.dat};
\addlegendentry{compilation}
\addplot[green!60!black] table {results/queries-m-KUS.dat};
\addlegendentry{KUS}
\addplot[violet] table {results/queries-m-rnd3sat.dat};
\addlegendentry{rnd3sat}
\end{axis}
\end{tikzpicture}
\caption{Time of the model counting query of Section~\ref{sec:queries} as a function of the circuit size, per benchmark family.\label{fig:queries-m}}
\end{figure}

Figure~\ref{fig:queries-m} reports the model counting times as a function of the circuit size.
Since \decdnnfrs{} counts models by evaluating the circuit in the counting semiring of Table~\ref{tab:semirings}, this experiment also measures the performance of the semiring evaluation of Section~\ref{sec:semiring}.
The 100 queries complete for 3,570 of the 3,596 circuits, in less than one second for 3,118 of them, with a median of 0.02~s, i.e., 0.2~ms per query.
As expected from an evaluation that traverses the circuit once per query, the time grows with the size of the circuit: on the circuits of size at least $10^5$, a query costs between 3.7 and 39~ns per unit of size for half of them, with a median of 20~ns.
The 26 runs that time out (8 from {\em competition}, 1 from {\em compilation}, and 17 from {\em KUS}) concern large circuits, all of size above $2.3 \cdot 10^8$, on which a query takes 12~s or more on average, so that the 100 queries cannot be answered within 20 minutes.
No run reaches the memory limit.
%

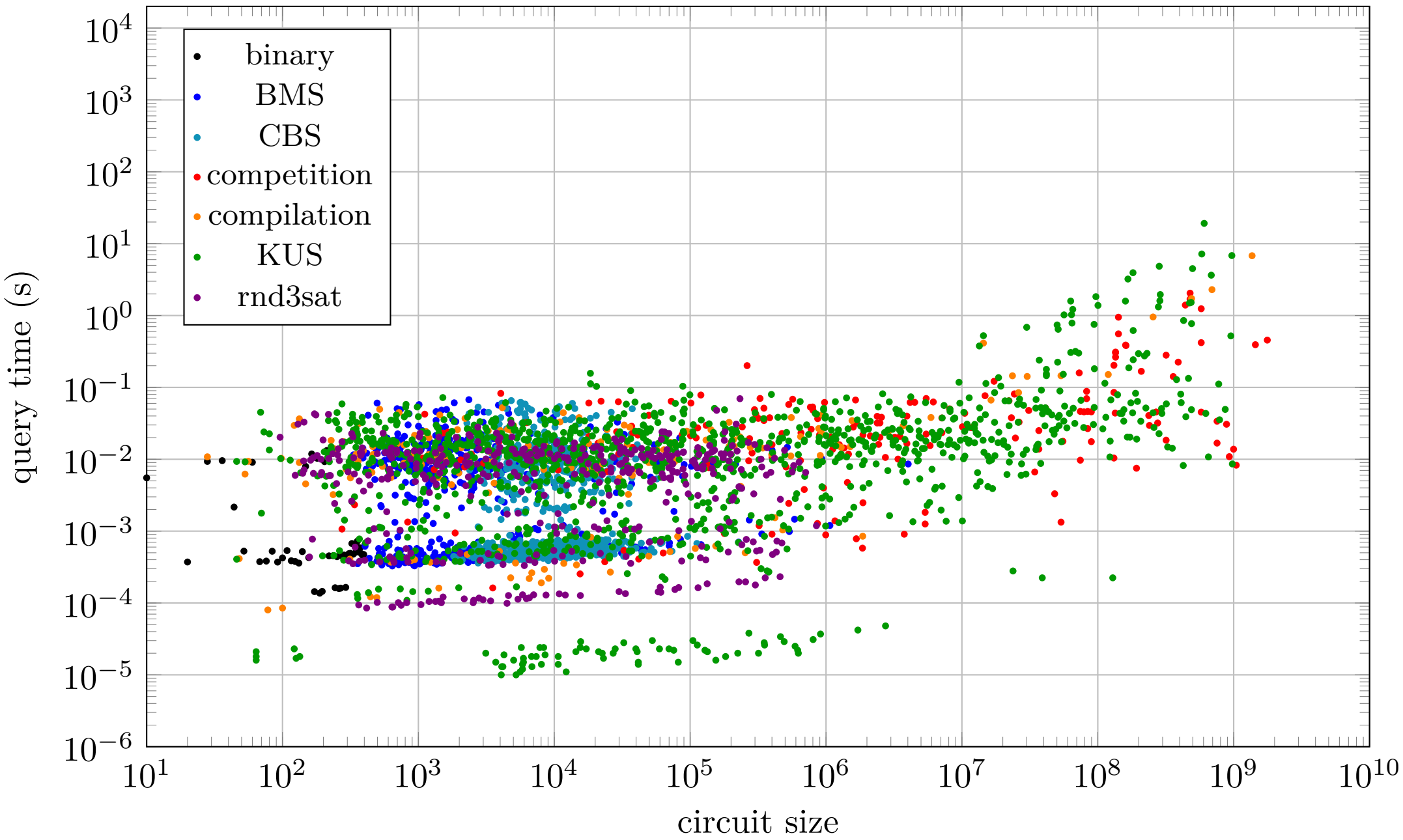
\begin{figure}[!h]
\centering
\begin{tikzpicture}
\begin{axis}[
    width=1\linewidth,
    height=0.65\linewidth,
    xlabel={circuit size},
    ylabel={query time (s)},
    xmode=log, xmin=10, xmax=1e10,
    ymode=log, ymin=1e-6, ymax=20000,
    legend pos=north west,
    legend style={font=\small},
    grid=major,
    every axis plot/.append style={only marks, mark=*, mark size=0.8pt}
]
\addplot[black] table {results/queries-d-binary.dat};
\addlegendentry{binary}
\addplot[blue] table {results/queries-d-BMS.dat};
\addlegendentry{BMS}
\addplot[cyan!70!black] table {results/queries-d-CBS.dat};
\addlegendentry{CBS}
\addplot[red] table {results/queries-d-competition.dat};
\addlegendentry{competition}
\addplot[orange] table {results/queries-d-compilation.dat};
\addlegendentry{compilation}
\addplot[green!60!black] table {results/queries-d-KUS.dat};
\addlegendentry{KUS}
\addplot[violet] table {results/queries-d-rnd3sat.dat};
\addlegendentry{rnd3sat}
\end{axis}
\end{tikzpicture}
\caption{Time of the model search query of Section~\ref{sec:queries} as a function of the circuit size, per benchmark family.\label{fig:queries-d}}
\end{figure}

Figure~\ref{fig:queries-d} reports the times of the model search query, which looks for a model extending the evidence; this query needs no preprocessing.
All the runs complete: the 100 queries take less than 0.1~s on 3,507 circuits and less than one second on 3,569 of them, the longest run taking 19.2~s on a {\em KUS} circuit of size $6.1 \cdot 10^8$.
Contrary to model counting, the time hardly depends on the size of the circuit: the median time is 4.5~ms for the circuits of size below $10^4$, and 38~ms for those of size between $10^7$ and $10^8$, against 48~s for model counting.
Indeed, model search does not need to traverse the whole circuit: \decdnnfrs{} performs a depth-first search from the root that stops as soon as a model is found and remembers the nodes proven unsatisfiable under the evidence, so that it usually explores only a small part of the circuit.

\begin{figure}[t]
\centering
\begin{tikzpicture}
\begin{axis}[
    width=0.98\linewidth,
    height=0.62\linewidth,
    xlabel={circuit size},
    ylabel={query time (s)},
    xmode=log, xmin=10, xmax=1e10,
    ymode=log, ymin=1e-6, ymax=20000,
    legend pos=north west,
    legend style={font=\small},
    grid=major,
    every axis plot/.append style={only marks, mark=*, mark size=0.8pt}
]
\addplot[black] table {results/queries-a-structure-order-binary.dat};
\addlegendentry{binary}
\addplot[blue] table {results/queries-a-structure-order-BMS.dat};
\addlegendentry{BMS}
\addplot[cyan!70!black] table {results/queries-a-structure-order-CBS.dat};
\addlegendentry{CBS}
\addplot[red] table {results/queries-a-structure-order-competition.dat};
\addlegendentry{competition}
\addplot[orange] table {results/queries-a-structure-order-compilation.dat};
\addlegendentry{compilation}
\addplot[green!60!black] table {results/queries-a-structure-order-KUS.dat};
\addlegendentry{KUS}
\addplot[violet] table {results/queries-a-structure-order-rnd3sat.dat};
\addlegendentry{rnd3sat}
\end{axis}
\end{tikzpicture}
\caption{Time of the direct access query of Section~\ref{sec:queries}, with the engine whose variable order is induced by the structure of the circuit, as a function of the circuit size, per benchmark family.\label{fig:queries-a-structure-order}}
\end{figure}
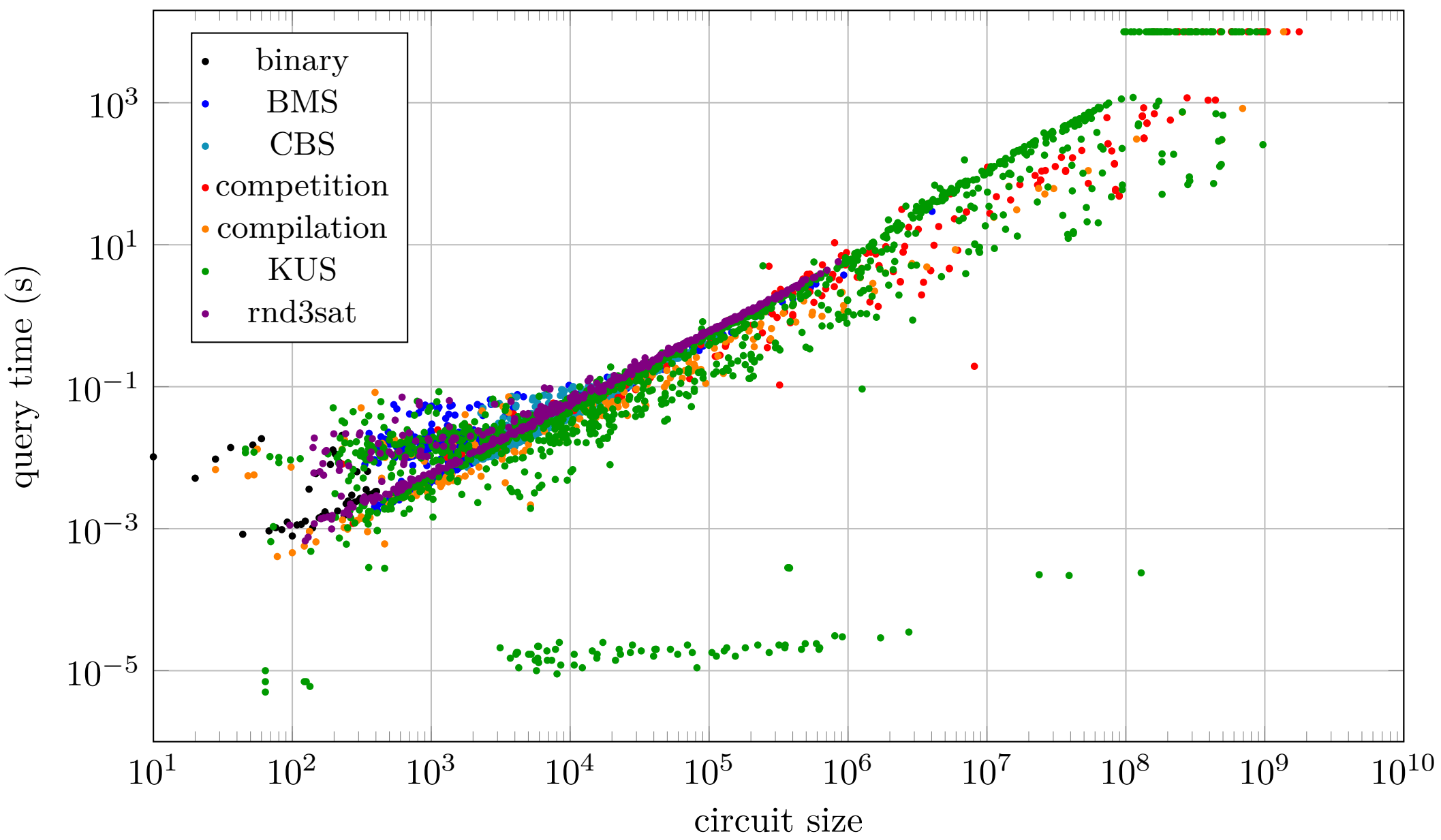

\subparagraph*{Direct access and sampling.}
%
Figures~\ref{fig:queries-a-var-order} and~\ref{fig:queries-a-structure-order} report the direct access times obtained with the lexicographic engine, with $\tau$ the order of the variable indices, and with the structural engine (Section~\ref{sec:queries}), respectively.
The structural engine answers the 100 queries for 3,529 circuits, with a median time of 0.04~s; its 67 failures (62 timeouts, 2 memory-outs, and 3 runs that produced no output) all come from the {\em competition}, {\em compilation}, and {\em KUS} families, and concern circuits of size above $9 \cdot 10^7$.
Its time grows linearly with the size of the circuit, since each query requires a counting pass under its evidence set followed by a traversal of the circuit: on the circuits of size at least $10^5$, a query costs between 22 and 66~ns per unit of size for half of them, and the 100 queries take between 1.6 and 3.4 times as long as the 100 model counting queries.
Counting the literals and the free variables of the edges in the size matters here: the {\em KUS} circuit \texttt{lss.sk\_6\_7}, on which the 100 queries take 467~s, has only 13,375 nodes and edges, but $2.2 \cdot 10^7$ literals on its edges and $2.1 \cdot 10^7$ free variables, i.e., a size of $4.3 \cdot 10^7$; with the number of nodes plus edges as size, 16 circuits that need more than 10~s would have a size below $10^5$.

The lexicographic engine is much slower: it answers the queries for 3,164 circuits only, with a median time of 1.7~s, and it is slower than the structural engine on all but 107 of them, by a factor of 48 in median.
Since it performs one counting pass per variable and rebuilds the evidence set before each of them, its cost grows with the size of the circuit and quadratically with the number of variables: it fails on 254 of the 257 circuits of size at least $10^7$, but also on 46 circuits of size below $10^6$, such as a {\em KUS} circuit of size 39,587 on which the 100 model counting queries take 0.01~s.
This is the price of an order that does not depend on the structure of the circuit.
\begin{figure}[t]
\centering
\begin{tikzpicture}
\begin{axis}[
    width=0.98\linewidth,
    height=0.62\linewidth,
    xlabel={circuit size},
    ylabel={query time (s)},
    xmode=log, xmin=10, xmax=1e10,
    ymode=log, ymin=1e-6, ymax=20000,
    legend pos=north west,
    legend style={font=\small},
    grid=major,
    every axis plot/.append style={only marks, mark=*, mark size=0.8pt}
]
\addplot[black] table {results/queries-a-var-order-binary.dat};
\addlegendentry{binary}
\addplot[blue] table {results/queries-a-var-order-BMS.dat};
\addlegendentry{BMS}
\addplot[cyan!70!black] table {results/queries-a-var-order-CBS.dat};
\addlegendentry{CBS}
\addplot[red] table {results/queries-a-var-order-competition.dat};
\addlegendentry{competition}
\addplot[orange] table {results/queries-a-var-order-compilation.dat};
\addlegendentry{compilation}
\addplot[green!60!black] table {results/queries-a-var-order-KUS.dat};
\addlegendentry{KUS}
\addplot[violet] table {results/queries-a-var-order-rnd3sat.dat};
\addlegendentry{rnd3sat}
\end{axis}
\end{tikzpicture}
\caption{Time of the direct access query of Section~\ref{sec:queries}, with the engine using the lexicographic order on the variables, as a function of the circuit size, per benchmark family.\label{fig:queries-a-var-order}}
\end{figure}
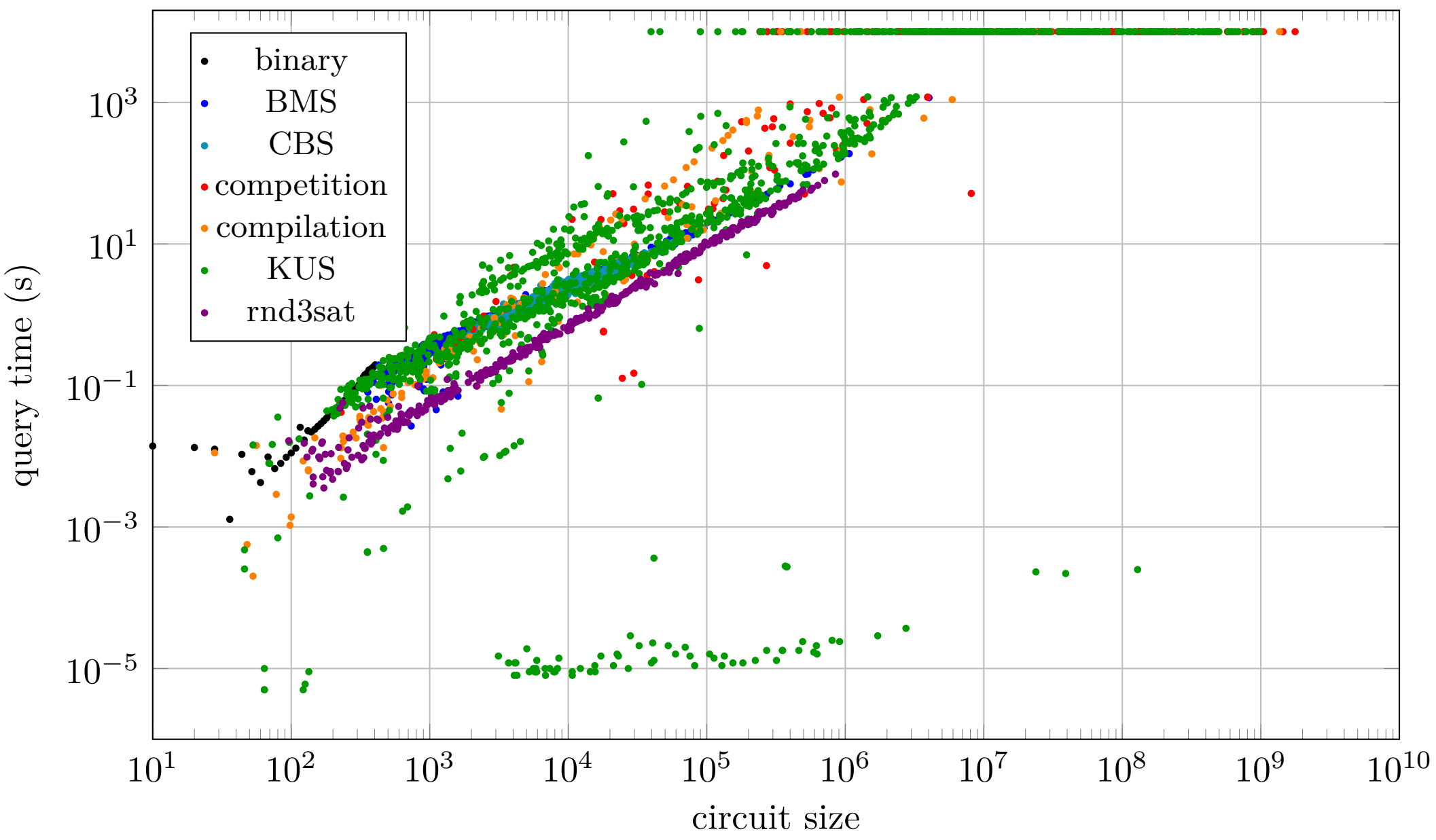
%
%

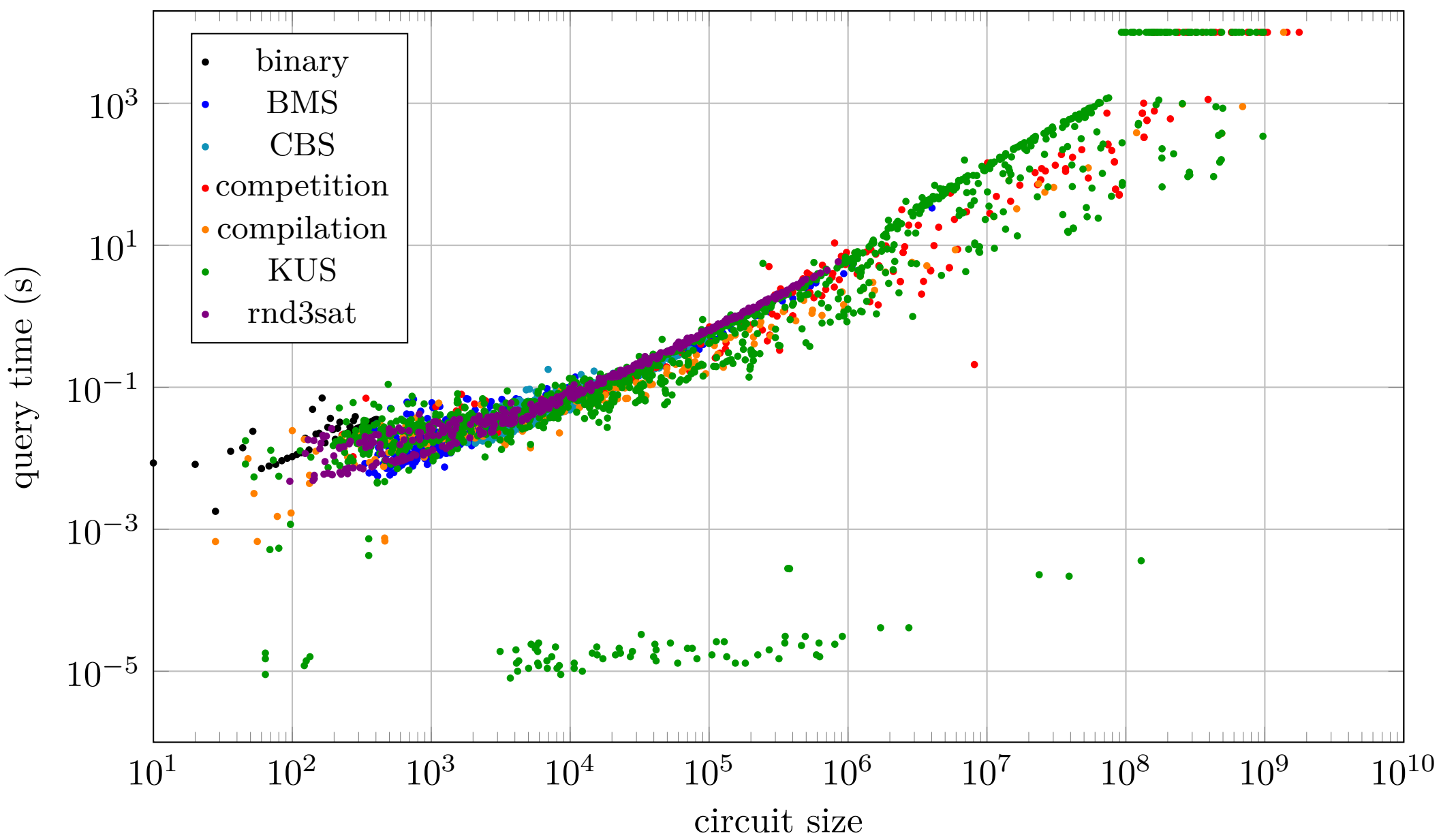
\begin{figure}[!h]
\centering
\begin{tikzpicture}
\begin{axis}[
    width=0.98\linewidth,
    height=0.62\linewidth,
    xlabel={circuit size},
    ylabel={query time (s)},
    xmode=log, xmin=10, xmax=1e10,
    ymode=log, ymin=1e-6, ymax=20000,
    legend pos=north west,
    legend style={font=\small},
    grid=major,
    every axis plot/.append style={only marks, mark=*, mark size=0.8pt}
]
\addplot[black] table {results/queries-u-binary.dat};
\addlegendentry{binary}
\addplot[blue] table {results/queries-u-BMS.dat};
\addlegendentry{BMS}
\addplot[cyan!70!black] table {results/queries-u-CBS.dat};
\addlegendentry{CBS}
\addplot[red] table {results/queries-u-competition.dat};
\addlegendentry{competition}
\addplot[orange] table {results/queries-u-compilation.dat};
\addlegendentry{compilation}
\addplot[green!60!black] table {results/queries-u-KUS.dat};
\addlegendentry{KUS}
\addplot[violet] table {results/queries-u-rnd3sat.dat};
\addlegendentry{rnd3sat}
\end{axis}
\end{tikzpicture}
\caption{Time of the uniform sampling query of Section~\ref{sec:queries} as a function of the circuit size, per benchmark family.\label{fig:queries-u}}
\end{figure}

Figure~\ref{fig:queries-u} reports the uniform sampling times; since the $i$-th query draws $i$ models, each run draws 5,050 models.
The sampler relies on the structural engine, and its results are close to those of Figure~\ref{fig:queries-a-structure-order}: it answers the queries for 3,525 circuits and fails on 71 of them (67 timeouts, 2 memory-outs, and 2 runs that produced no output), and, on the circuits of size at least $10^5$, its time is between 1.04 and 1.15 times that of the 100 direct access queries for half of them.
Drawing 5,050 models instead of 100 thus costs only 7\% more time in median: the time is dominated by the counting pass performed for each evidence set, and retrieving a model is cheap in comparison.

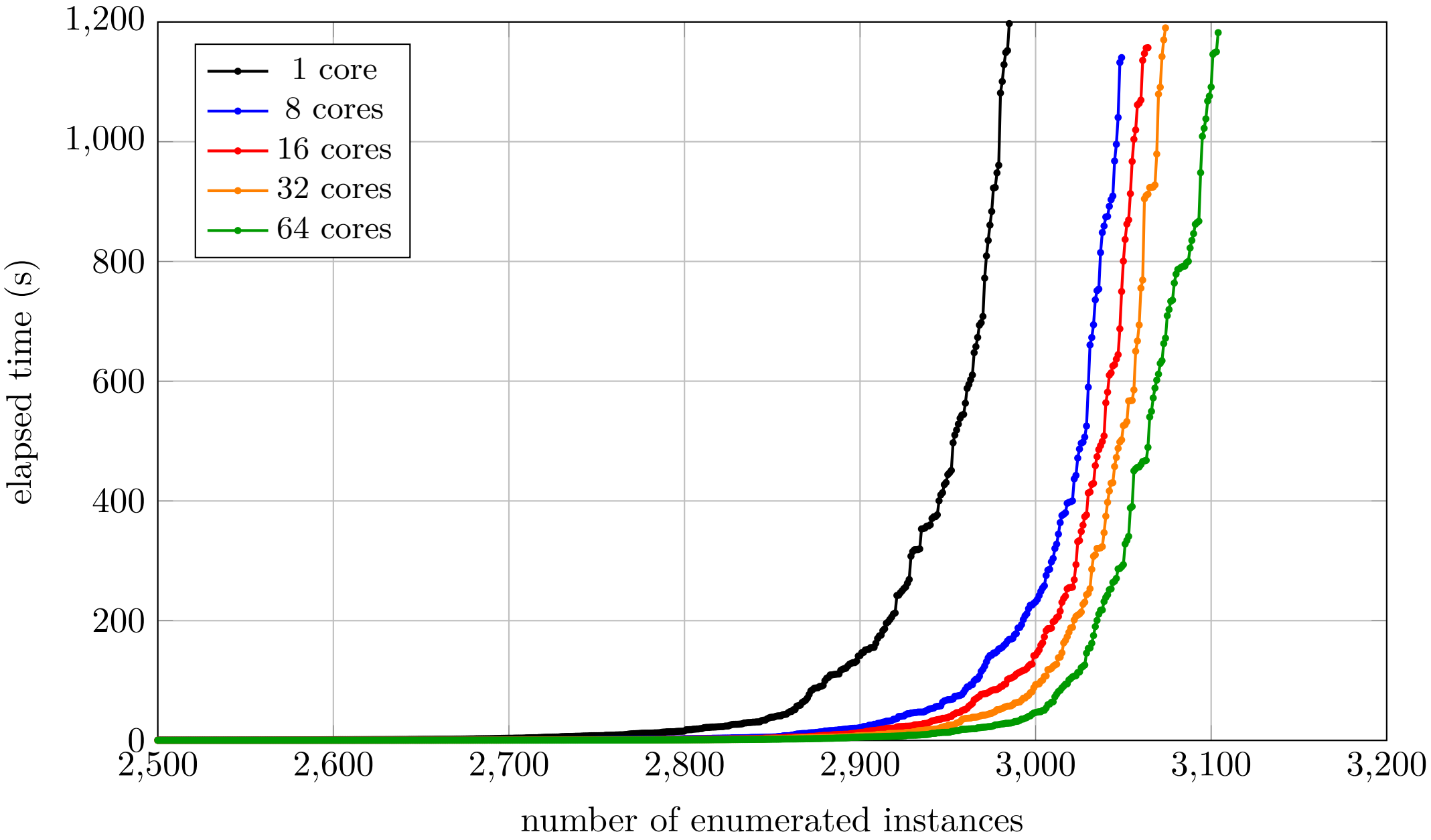
\begin{figure}[t]
\centering
\begin{tikzpicture}
\begin{axis}[
    width=0.98\linewidth,
    height=0.62\linewidth,
    xlabel={number of enumerated instances},
    ylabel={elapsed time (s)},
    xmin=2500, xmax=3200,
    xtick distance=100,
    ymin=0, ymax=1200,
    ytick distance=200,
    legend pos=north west,
    legend style={font=\small},
    grid=major,
    every axis plot/.append style={thick, mark=*, mark size=0.6pt}
]
\addplot[black] table {results/enum-solved-1c.dat};
\addlegendentry{1 core}
\addplot[blue] table {results/enum-solved-8c.dat};
\addlegendentry{8 cores}
\addplot[red] table {results/enum-solved-16c.dat};
\addlegendentry{16 cores}
\addplot[orange] table {results/enum-solved-32c.dat};
\addlegendentry{32 cores}
\addplot[green!60!black] table {results/enum-solved-64c.dat};
\addlegendentry{64 cores}
\end{axis}
\end{tikzpicture}
\caption{Elapsed time needed to reach a given number of completed model enumerations, for 1, 8, 16, 32, and 64 cores.\label{fig:enum-solved}}
\end{figure}

\subparagraph*{Model enumeration.}
We conducted experiments to compare how the number of cores affects the computation time, launching the parallel enumeration of Section~\ref{sec:parallel} with 1, 8, 16, 32, and 64 cores.
In these experiments, we considered partial models with the default batch size. Models are not printed.
%
Figure~\ref{fig:enum-solved} reports, for each number of cores, the elapsed time needed to complete a given number of enumerations.
Most enumerations are short: 2,592 of them take less than one second with a single core, so that the curves only differ on the last few hundred circuits, and the figure starts at 2,500 enumerations.
Within the timeout, a single core enumerates all the models of 2,985 circuits, and 8, 16, 32, and 64 cores those of 3,049, 3,064, 3,074, and 3,104 circuits, respectively; the 492 remaining circuits cannot be enumerated within 20 minutes, even with 64 cores.
The gain is clearer on the time needed to complete a given number of enumerations: the 2,985th fastest enumeration takes 20 minutes with a single core, but only 169, 103, 57, and 29~s with 8, 16, 32, and 64 cores, respectively.
%

\begin{figure}[t]
\centering
\begin{tikzpicture}
\begin{axis}[
    width=0.98\linewidth,
    height=0.62\linewidth,
    xlabel={computation time with 1 core (s)},
    ylabel={speedup over 1 core},
    xmode=log,
    xmin=1, xmax=1200,
    ymin=0, ymax=45,
    ytick distance=8,
    legend pos=north west,
    legend style={font=\small},
    grid=major,
    every axis plot/.append style={only marks, mark=*, mark size=0.8pt}
]
\addplot[blue] table {results/enum-speedup-8c.dat};
\addlegendentry{8 cores}
\addplot[red] table {results/enum-speedup-16c.dat};
\addlegendentry{16 cores}
\addplot[orange] table {results/enum-speedup-32c.dat};
\addlegendentry{32 cores}
\addplot[green!60!black] table {results/enum-speedup-64c.dat};
\addlegendentry{64 cores}
\end{axis}
\end{tikzpicture}
\caption{Speedup of the parallel model enumeration of Section~\ref{sec:parallel} with 8, 16, 32, and 64 cores. Each point is a circuit enumerated with a given number of cores: its abscissa is the enumeration time with a single core, and its ordinate is the single-core time divided by the time with that number of cores.\label{fig:enum-speedup}}
\end{figure}
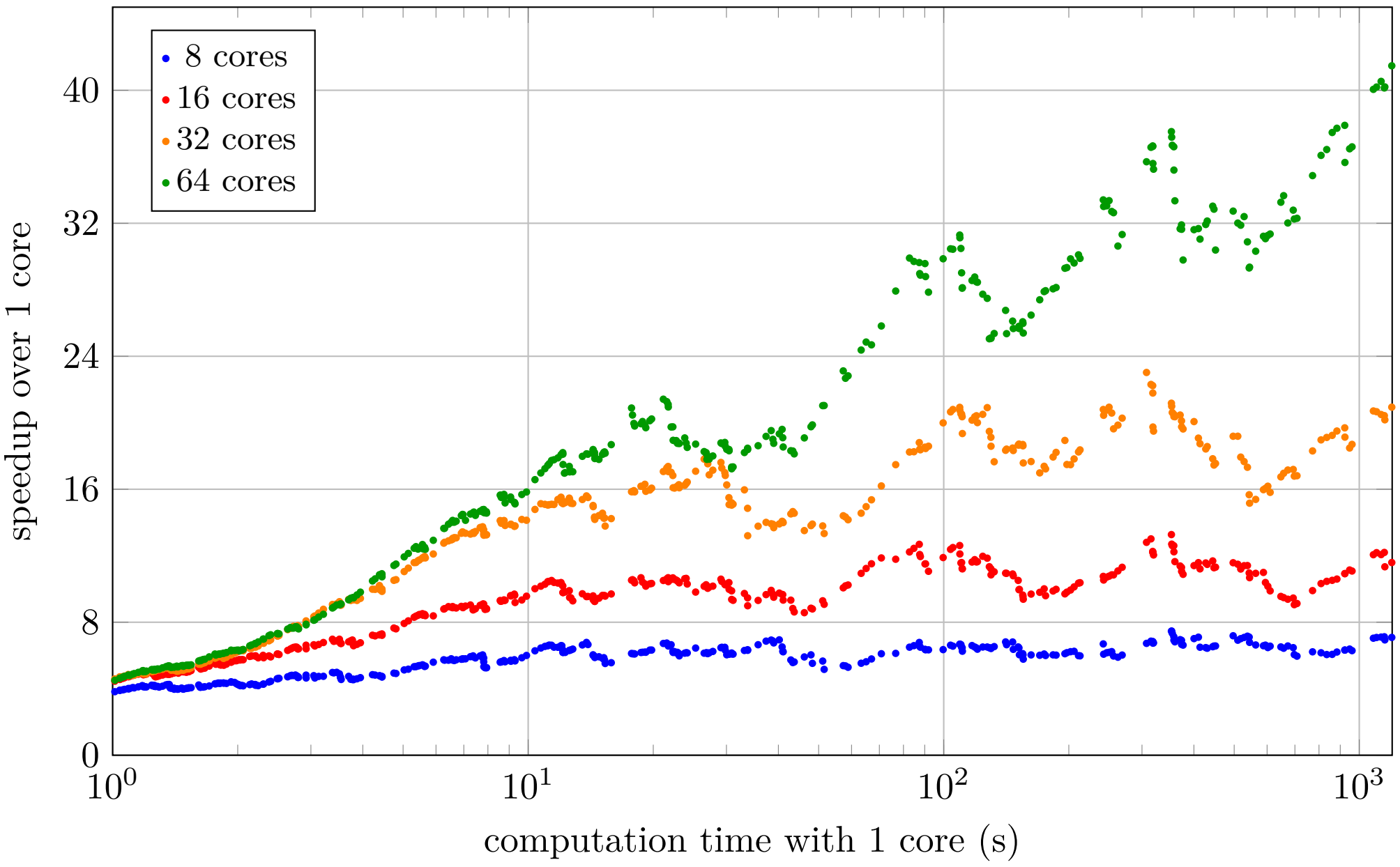

Figure~\ref{fig:enum-speedup} reports the speedup over a single core as a function of the sequential time, on the 393 circuits whose enumeration takes between one second and the timeout with a single core.
The median speedup is $5.97$, $9.48$, $14.27$, and $17.88$ with 8, 16, 32, and 64 cores, i.e., an efficiency of $75\%$, $59\%$, $45\%$, and $28\%$, respectively.
The speedup grows with the sequential time, since a part of the work does not benefit from additional cores: the start-up of the program, and the counting pass that each thread performs before it starts enumerating.
On the shortest enumerations, the measures are consistent with such a sequential part of about 0.2~s: on the 69 circuits enumerated in one to two seconds by a single core, the median speedup does not exceed $5.3$, whatever the number of cores.
On the 57 circuits that take more than 300~s with a single core, the median speedup reaches $6.73$, $11.31$, $19.13$, and $33.26$, i.e., an efficiency of $84\%$, $71\%$, $60\%$, and $52\%$, and the largest speedup is $41.5$ with 64 cores.
The efficiency thus still decreases with the number of cores on long enumerations; beyond 8 cores, the threads run on several NUMA areas, which presumably makes their accesses to the shared circuit more costly.

\section{Conclusion and future work~\label{sec:conclu}}
In this paper, we presented \decdnnfrs{}, a reasoner for \dDNNF{} circuits made of a Rust library, a command-line application, and C and Python bindings.
It answers satisfiability, model counting, model enumeration, direct access, and uniform sampling queries under an arbitrary set of evidence literals.
All these queries rely on two mechanisms: implicit conditioning, which takes the evidence into account without modifying the circuit, and dynamic smoothness, which takes the free variables of the edges into account without smoothing the circuit, so that the circuit produced by the compiler is queried as is.
This article extends the conference version in two directions.
First, model enumeration is parallelized: the threads repeatedly claim batches of consecutive model indices, jump to the first model of their batch with the structural direct access engine, and enumerate the rest of the batch sequentially, the bound of the next batch being the only data they share.
Second, the counting engine evaluates the circuit over any commutative semiring, which covers weighted model counting, probabilistic inference, and the cost of a cheapest model, while preserving implicit conditioning and dynamic smoothness; new semirings can be defined outside the library.

The experiments show that model search answers almost instantly, even on the largest circuits, since it usually explores a small part of them.
The cost of the structural direct access engine and of the sampler is dominated by their counting pass, whereas the lexicographic engine pays for an order that does not depend on the circuit with one counting pass per variable.
Finally, the parallel enumeration scales with the number of cores on long enumerations.
On short ones, the speedup is limited by the work done before the enumeration starts, namely the start-up and the counting pass of each thread, which takes the same time whatever the number of threads.

These results suggest several improvements of the engine.
The lexicographic engine runs a complete counting pass for each variable, whereas adding a literal to the evidence only changes the values of the nodes above the edges where its variable occurs, as a label or as a free variable; updating these values incrementally would narrow the gap with the structural engine, while keeping an order that does not depend on the circuit.
In the parallel enumeration, every thread runs the same counting pass before claiming its first batch, and stores its own copy of the counts; computing them once, in parallel, and sharing them among the threads would shorten the work done before the enumeration starts, and reduce the memory footprint.
More generally, the bottom-up evaluation could be run on GPUs, as done by KLay~\cite{DBLP:conf/iclr/MaeneDM25}, which reorganizes arithmetic circuits into layers so that their evaluation reduces to the index and scatter operations of tensor libraries.
Implicit conditioning fits this setting well, since it amounts to changing the weights of the falsified literals, so that many evidence sets could be evaluated in a single batch.
This applies directly to the semirings whose values have a fixed size, such as floating-point numbers, whereas the arbitrary-precision integers used for model counting would require a dedicated representation.

The semiring evaluation also opens the way to new queries.
The direct access, sampling, and enumeration engines rely on model counts, whereas the evaluation stores the value of every node for any semiring.
A top-down traversal that selects, at each OR gate, an edge reaching the optimum would return a model of minimum cost, or a most probable explanation, instead of its value only.
Selecting each edge with a probability proportional to its value under the probability semiring would sample the models according to their weights, as in~\cite{DBLP:conf/tacas/GuptaSRM19}, but under evidence and without smoothing the circuit.

Beyond \dDNNF{}, the reasoner could handle other target languages that relax or extend it.
Weak DNNF circuits~\cite{DBLP:conf/aaai/IllnerK24} allow a restricted form of variable sharing between the inputs of AND gates, symmetry-driven decision diagrams (Sym-DDG)~\cite{DBLP:conf/ecai/BartKLM14} exploit the symmetries of the formula to obtain more compact circuits, and extended affine decision trees (EADT)~\cite{DBLP:conf/ijcai/KoricheLMT13} label their decision nodes with affine clauses instead of variables.
Sym-DDG and EADT were both designed to support model counting, but each of these languages comes with new kinds of nodes, to which implicit conditioning, dynamic smoothness, and the top-down queries must be adapted, and the set of queries that remain tractable differs from one language to another.

On the engineering side, the command-line application answers one query per execution, and thus reads the circuit again for each query; a query protocol and a persistent server mode would remove this cost for the applications that do not embed the library.
The library and the command-line application are built from the same crate, so that the library depends on packages that only the application needs, such as argument parsing and log formatting; separating them would lighten the projects that embed \decdnnfrs{}.
We also plan to support high-level variables, such as categorical or numerical ones, so that queries can be stated over the variables of the application domain.
Another direction is a distributed variant of the engine, to be combined with the distributed compiler of~\cite{DBLP:conf/kr/LagniezL26}.
Finally, the binary format of \decdnnfrs{} is parsed much faster than the textual format of \dfour{}, but it is specific to the tool; defining a standard binary exchange format with the knowledge compilation community would let compilers produce it directly, and spare every reasoner the parsing of verbose text formats.



\bibliography{bib}

\end{document}